\pdfoutput=1
\documentclass[letterpaper]{article}
\usepackage[ccby]{aaai2027}
\usepackage[hyphens]{url}
\usepackage{graphicx}
\usepackage{natbib}
\usepackage{caption}
\usepackage{algorithm}
\usepackage{algorithmic}
\usepackage{booktabs}

\usepackage{amsmath}
\usepackage{amssymb}
\usepackage{amsthm}
\theoremstyle{plain}
\newtheorem{theorem}{Theorem}
\newtheorem{proposition}{Proposition}
\newtheorem{lemma}{Lemma}
\newtheorem{corollary}{Corollary}
\theoremstyle{definition}
\newtheorem{definition}{Definition}
\newtheorem{assumption}{Assumption}
\newtheorem{remark}{Remark}

\newenvironment{flowtable}{\begin{minipage}[t]{0.47\textwidth}\centering\small}{\end{minipage}}
\newenvironment{widetable}{\begin{minipage}[t]{\textwidth}\centering\small}{\end{minipage}}
\newcommand{\X}{\mathcal{X}}
\newcommand{\R}{\mathcal{R}}
\newcommand{\N}{\mathcal{N}}
\newcommand{\Hoff}{\mathcal{H}_{\mathrm{off}}}
\newcommand{\conv}{\operatorname{conv}}
\newcommand{\cl}{\operatorname{cl}}
\newcommand{\inter}{\operatorname{int}}
\newcommand{\codefootnote}{footnote~1}

\title{Certified Local Refinement of Neural Abstractions}
\author{
    El Houssine Bakhori\textsuperscript{\rm 1},
    Sadek Belamfedel Alaoui\textsuperscript{\rm 1},
    Yassine Kali\textsuperscript{\rm 2},
    Adnane Saoud\textsuperscript{\rm 1}
}
\affiliations{
    \textsuperscript{\rm 1}College of Computing, University Mohammed VI Polytechnic (UM6P), Benguerir, Morocco\\
    \textsuperscript{\rm 2}School of Engineering, Universit\'e du Qu\'ebec en Abitibi-T\'emiscamingue (UQAT), Rouyn-Noranda, QC J9X 5E4, Canada\\
    \{elhoussine.bakhori, sadek.belamfedel, adnane.saoud\}@um6p.ma, yassine.kali@uqat.ca
}

\begin{document}

\maketitle

\begin{abstract}
A neural abstraction of a function is a ReLU network together with a certified bound on the
approximation error. The input domain is covered by boxes, each with its own certified bound,
and the global bound is the largest of them. To reduce this bound, one retrains
the network and re-certifies every box, at a cost that grows with the number of boxes
and the dimension. In this paper, we propose a new refinement strategy where we reduce the
certified bound only on a selected region and leave the network unchanged everywhere else. A bottleneck adapter is added to the frozen network, and
its correction is constrained during training to be exactly zero outside the region, so only
the boxes that intersect it are re-certified. This locality constraint is generated on demand by a
mixed-integer program, one inequality at a time, without enumerating the linear regions of the
network. On the Van der Pol numerical example, the bound of the worst box falls from $0.822$ to $0.316$, the network
is proved unchanged outside the region, and $4$ of the $36$ boxes are re-certified, with $1{,}893$
certifier queries against $16{,}109$ for a full re-certification. On $2{,}304$ boxes, the query
ratio reaches $19$ at about half the wall-clock time. Global fine-tuning aimed at the region
loosens $15$ boxes outside it and raises the global bound to $0.959$. Repeated worst-box
corrections lower the global bound from $0.822$ to $0.416$, and from $0.120$ to $0.094$ on a
three-dimensional system. The locality constraint is built in up to seven dimensions.
\end{abstract}

\section{Introduction}
A guarantee about a complex function is easier to establish on a surrogate simple enough to analyse,
provided the surrogate comes with a certified bound on how far it departs from the original.
Classical surrogates expand the function in a fixed basis, as Taylor models pair a polynomial
with a certified remainder \citep{berz1998verified}. Neural networks learn their basis from data,
and on a broad class of functions this gives an error rate independent of the input dimension
\citep{barron1993universal}. A
neural abstraction is such a surrogate: a rectified linear unit (ReLU) network with a certified
bound on its approximation error, so that a property proved on the network transfers to the function
up to that bound \citep{abate2022neural}. Safety of a nonlinear dynamical system, or any property of a
function too complex to verify directly, can then be proved on the network instead
\citep{mathiesen2025certified}.

The certified bound enters this transfer as a margin: in the dynamical setting it is the radius of
a disturbance added to the network, so a looser bound weakens what can be proved. The global bound is one number
over the whole domain, fixed once the network is trained, while the error is
uneven: the network fits well over most of the domain and poorly over a small part, which alone
sets the global bound. A finer view covers the domain with boxes or with the linear regions of
the network, each with its own certified bound, the largest being the global bound
\citep{edwards2023trade}. Reducing the bound of one box has until now meant
retraining and certifying from scratch, at a cost that grows with the number of boxes and
the dimension, and retraining can loosen bounds that were already tight. No existing
primitive reduces the bound on a selected region and leaves the certificates of all other
boxes exactly intact. Repair methods either act globally or keep the output unchanged only
outside a support wider than the repaired region \citep{fu2022sound}, so the boxes around it
must be re-certified or their bounds inflated.

We introduce such a primitive: a small bottleneck adapter \citep{houlsby2019parameter}
added to the frozen network, whose correction is constrained during training to be exactly zero
outside a selected region. Our contributions are the following.
\begin{itemize}
\item Local refinement: a correction that is exactly zero outside the selected region, so the
corrected network stays a plain ReLU network and only the boxes that intersect the region are
re-certified (Sections~\ref{sec:adapter}, \ref{sec:locality} and~\ref{sec:footprint}).
\item Lazy exact locality: mixed-integer separation adds one inequality at a time, with neither
linear-region enumeration nor the loose bounds of bound propagation (Section~\ref{sec:enclosure}).
\item Floors that certify, before any training, that a target is out of reach, and a worst-first
loop that never increases the global bound (Sections~\ref{sec:floors} and~\ref{sec:minimax}).
\item An evaluation against global and last-layer fine-tuning, end to end up to three dimensions
and up to seven for the locality constraint, including the price of neuron-wise locality. On $2{,}304$ boxes, re-certifying the footprint takes
$19$ times fewer queries than full re-certification (Section~\ref{sec:numerical}).
\end{itemize}

Each main result is stated with a proof sketch. Complete proofs are in the
appendix.\footnote{Code: \url{github.com/wh0seen/certified-local-refinement}}

\section{Related Work}
\label{sec:related}

\paragraph{Provable repair.}
The closest line of work edits a trained network to satisfy an output specification on a region.
REASSURE \citep{fu2022sound} adds a patch that is affine on a faulty linear region $A$ of the
network, multiplied by a support network that equals one on $A$ and decays to zero over a margin of
width $1/\gamma$. Being continuous, the support cannot vanish next to $A$, so for large enough
$\gamma$ their Theorem~3 guarantees an unchanged output only on the linear regions disjoint
from $A$. On the adjacent ones, the specification still holds but the output may change. Their
feature-space variant loses locality in the input space. Our
correction is exactly zero outside the selected region (Theorem~\ref{thm:locality}), so a
certificate is affected only if its box intersects that region. \citet{sotoudeh2021provable}
repair one layer by a linear program under fixed activation patterns. Their polytope repair
enumerates linear regions, which they report scales only to
two-dimensional polytopes on networks of about $13{,}000$ parameters. We adopt their separation between the parameters that decide
where a correction is active and those that decide what it adds, projecting the former onto the
locality set and leaving the latter free. \citet{tao2023architecture} edit a layer and all
downstream biases, and \citet{goldberger2020minimal}, \citet{yang2022repair} and
\citet{ma2025provable} find a minimal weight change, repair against a reachability specification, and
synthesise a repair from a preimage, all changing the function globally. None targets a certified
bound on the error against a known function, states an impossibility result, or accounts for
re-certification cost.

\paragraph{Certified neural approximations.}
Neural abstractions \citep{abate2022neural} synthesise a network with a certified bound on the error
against known dynamics, and reducing it means re-running the whole counterexample-guided loop
\citep{clarke2000counterexample} at a smaller target. \citet{edwards2023trade} compute a local bound
per linear region of a fixed network, without changing it. The certifier
we build on \citep{mathiesen2025certified} splits the domain adaptively into boxes, bounds the
error on each with a first-order Taylor model, and discharges the resulting queries with the Marabou
verifier \citep{katz2019marabou,wu2024marabou}. Its boxes form the certificate we take as input, and it never changes
the network. On its largest benchmark, certification takes $89$ hours over about $3.5$ million
boxes. Section~\ref{sec:num-baselines} measures the cost of re-certifying after a change.

\paragraph{Incremental verification.}
The incremental verifier of \citet{ugare2023incremental} reuses the branch-and-bound tree of an
earlier run, proof transfer carries certificates to approximate or quantised versions
\citep{ugare2022proof}, and proof sharing amortises over inputs \citep{fischer2022shared}. All assume
a network-wide change and none exploits a change that is exactly zero outside a known region. Our
footprint result (Theorem~\ref{thm:footprint}) is the limiting case, where the certificates
outside the selected region are inherited verbatim.

\section{Preliminaries}
\label{sec:prelim}

A feed-forward neural network
$\mathcal{N}:\mathbb{R}^n\to\mathbb{R}^m$ with $L$ hidden layers carries an input $x=h_0$ through
hidden activations $h_\ell=\sigma(W_\ell h_{\ell-1}+b_\ell)$, $\ell=1,\dots,L$, to the affine output
$\mathcal{N}(x)=W_{\mathrm{out}}h_L+b_{\mathrm{out}}$. Layer $\ell$ has $n_\ell$ neurons,
so $W_\ell\in\mathbb{R}^{n_\ell\times n_{\ell-1}}$ with $n_0=n$, and
$W_{\mathrm{out}}\in\mathbb{R}^{m\times n_L}$. We take $\sigma$ to be the ReLU
$\sigma(t)=\max(t,0)$, which loses no generality for piecewise-affine activations
\citep{yarotsky2017error}. Such a network is itself piecewise affine: it partitions
$\mathbb{R}^n$ into finitely many linear regions, maximal connected sets on which every hidden
ReLU has a fixed activation pattern and $\mathcal{N}$ is therefore affine
\citep{montufar2014number,arora2018understanding}. Let $f:\mathcal{X}\to\mathbb{R}^m$ be the function to abstract, continuous on a compact set
$\mathcal{X}\subset\mathbb{R}^n$. The error of a network is measured in the supremum norm,
$\sup_{x\in\mathcal{X}}\|f(x)-\mathcal{N}(x)\|_\infty$.

\begin{definition}[Neural abstraction \citep{abate2022neural}]
\label{def:abstraction}
A neural abstraction of $f$ is a neural network $\mathcal{N}:\mathbb{R}^n\to\mathbb{R}^m$
with a certified bound $\varepsilon>0$ such that
\[
  \|f(x)-\mathcal{N}(x)\|_\infty\le\varepsilon, \ \forall x\in\mathcal{X}.
\]
\end{definition}

A single global bound is coarse. \citet{edwards2023trade} certify a separate bound for each linear region.
The parts of the domain where the error is large need not align with linear regions, so we cover
$\mathcal{X}$ with boxes of our own choosing and certify a bound on each, as existing certifiers
do. Definition~\ref{def:cert} is not new: it formalises these per-box bounds.

\begin{definition}[Box certificate]
\label{def:cert}
A box certificate for a network $\mathcal{N}$ and function $f$ is a finite family
$\mathcal{C}=\{(B,\varepsilon_B)\}_{B\in\mathcal{B}}$, where $\mathcal{B}$ covers
$\mathcal{X}$ with boxes (axis-aligned hyperrectangles), that is,
$\mathcal{X}\subseteq\bigcup_{B\in\mathcal{B}}B$, and each bound holds on its box,
\[
  \sup_{x\in B\cap\mathcal{X}}\|f(x)-\mathcal{N}(x)\|_\infty\le\varepsilon_B, \ \forall B\in\mathcal{B}.
\]
Its global bound is $\varepsilon_{\mathcal{C}}=\max_{B\in\mathcal{B}}\varepsilon_B$.
\end{definition}

A network with a box certificate is a certified neural abstraction with global bound
$\varepsilon_{\mathcal{C}}$, attained at one or more worst boxes, which refinement targets.
The certifier of \citet{mathiesen2025certified} produces such a family, and we use it as a
black box returning per-box certificates or a counterexample.

\begin{remark}[Choice of the boxes]
The domain $\mathcal{X}$ is given by the application. The method's single assumption
(Assumption~\ref{asm:box}) is that $\mathcal{X}$ is a box and the selected region a box or a union of
boxes. The proposed approach easily extends to polytope domains, since the mixed-integer programs of Section~\ref{sec:enclosure}
accept any linear constraints. Only two properties of $\mathcal{C}$ are
used below: the boxes cover $\mathcal{X}$, and each carries a valid local bound. They may differ in
size or overlap, and we assume no relation between them and the internal structure of
$\mathcal{N}$. Their choice therefore affects cost but not soundness. After a correction, only the
boxes that intersect the selected region are re-certified, and a finer cover lowers their fraction.
The selected region is built from the certificate (Section~\ref{sec:problem}), as tight as possible
around the boxes with the largest $\varepsilon_B$, or as all boxes whose bound exceeds a target
bound.
\end{remark}

\section{Problem Formulation}
\label{sec:problem}

Fix a certified neural abstraction $(\mathcal{N},\mathcal{C})$ with global bound
$\varepsilon_{\mathcal{C}}$. A selected region $\mathcal{R}$ is a box or a finite union of boxes of
$\mathcal{C}$, and $\varepsilon'\in(0,\varepsilon_{\mathcal{C}})$ is a target bound required on
$\mathcal{R}$.

We seek a network $\mathcal{N}'$ with three properties.
\begin{itemize}
\item[(G1)] Target bound: $\|f(x)-\mathcal{N}'(x)\|_\infty\le\varepsilon', \ \forall x\in\mathcal{R}$.
\item[(G2)] Preservation: $\mathcal{N}'(x)=\mathcal{N}(x), \ \forall x\in\mathcal{X}\setminus\mathcal{R}$.
\item[(G3)] Verifiability: $\mathcal{N}'$ is a feed-forward ReLU network.
\end{itemize}

Goal (G2) is a condition on the function itself, so every box of $\mathcal{C}$ that does not
intersect $\mathcal{R}$ keeps its certificate with no re-certification. Goal (G3) makes
$\mathcal{N}'$ a network the same certifier accepts, so the boxes that intersect
$\mathcal{R}$ can be re-certified with it. If $\mathcal{R}$ is every box whose bound exceeds $\varepsilon'$, the three goals bring
$\varepsilon_{\mathcal{C}}$ down to $\varepsilon'$, since the bounds outside $\mathcal{R}$ are already
at most $\varepsilon'$. The floors of Section~\ref{sec:floors} show in advance when (G1) cannot be
attained.

\section{Main Results}
\label{sec:results}

We attach a bottleneck adapter to the frozen network (G3), constrain its correction to be exactly
zero outside $\mathcal{R}$ (G2), and train it toward the target bound on $\mathcal{R}$ (G1).
Algorithm~\ref{alg:refine} lists the steps, each with the subsection that justifies it. Each step
takes a worst box as $\mathcal{R}$ and a target above its floor (lines~\ref{alg:pick}
and~\ref{alg:target}). Starting from an empty working set (line~\ref{alg:empty}), it alternates
training (line~\ref{alg:train}) with a mixed-integer oracle (line~\ref{alg:oracle}) that either
proves every neuron off outside $\mathcal{R}$ or returns a violating off-region feature, which joins
the working set (line~\ref{alg:add}), for at most $K$ rounds (line~\ref{alg:cap}). A passing
correction is re-certified on the footprint (line~\ref{alg:recert}) and kept only if the worst bound
falls and no other bound rises (line~\ref{alg:accept}). The loop ends when no worst box improves
(line~\ref{alg:stop}).

\begin{algorithm}[t]
\caption{Local refinement of a certified neural abstraction}
\label{alg:refine}
\begin{algorithmic}[1]
\REQUIRE $(\mathcal{N},\mathcal{C})$, width $d$, round cap $K$
\REPEAT
\STATE $\mathcal{R}\gets B^\star$, a worst box of $\mathcal{C}$\label{alg:pick}
\STATE $\varepsilon'\gets$ a target in $[\varphi(B^\star),\varepsilon_{B^\star})$\label{alg:target} \COMMENT{\S\ref{sec:floors}}
\STATE $\mathcal{H}_{\mathrm{off}}\gets\emptyset$\label{alg:empty}
\REPEAT
\STATE $\Phi\gets\textsc{Train}(\mathcal{H}_{\mathrm{off}})$\label{alg:train} \COMMENT{\S\ref{sec:training}}
\STATE $(\mu,y^\star)\gets\textsc{Oracle}(\Phi)$\label{alg:oracle} \COMMENT{\S\ref{sec:enclosure}}
\IF{$\mu>0$}
\STATE $\mathcal{H}_{\mathrm{off}}\gets\mathcal{H}_{\mathrm{off}}\cup\{h_L(y^\star)\}$\label{alg:add}
\ENDIF
\UNTIL{$\mu\le0$ or $K$ rounds}\label{alg:cap}
\IF{$\mu\le0$}
\STATE re-certify $\mathcal{N}+\Phi$ on the footprint\label{alg:recert} \COMMENT{\S\ref{sec:footprint}}
\STATE accept if $\varepsilon_{B^\star}$ falls and no bound rises\label{alg:accept}
\ENDIF
\UNTIL{no worst box improves}\label{alg:stop} \COMMENT{\S\ref{sec:minimax}}
\RETURN $(\mathcal{N},\mathcal{C})$
\end{algorithmic}
\end{algorithm}

\subsection{Bottleneck adapter correction}
\label{sec:adapter}
We correct the network with a small trainable module, the adapter of
\citet{houlsby2019parameter}, and keep $\mathcal{N}$ frozen, which preserves its certificate.
Low-rank adaptation \citep{hu2022lora} is as parameter-efficient but changes the function
globally, whereas the constraint of Section~\ref{sec:locality} confines ours. An adapter is a
bottleneck module with a skip connection and one hidden layer of $d\le n_L$ neurons,
$u\mapsto u+W_{\mathrm{up}}\mathrm{ReLU}(W_{\mathrm{down}}u+b_{\mathrm{down}})+b_{\mathrm{up}}$. We place one adapter on the last hidden activation $h_L$, which the readout turns into the output
through $\mathcal{N}=W_{\mathrm{out}}h_L+b_{\mathrm{out}}$. We drop the up-projection bias, since a
constant offset cannot be confined to $\mathcal{R}$ whereas the ReLU term can, and the linear readout
absorbs the up-projection, giving
\begin{align}
\label{eq:adapter}
  \begin{split}
    \mathcal{N}'(x)&=\mathcal{N}(x)+\Phi(x),\\
    \Phi(x)&=M\,\mathrm{ReLU}\!\big(W_{\mathrm{down}}h_L(x)+b_{\mathrm{down}}\big),
  \end{split}
\end{align}
with $M=W_{\mathrm{out}}W_{\mathrm{up}}$. The parameters $W_{\mathrm{down}}\in\mathbb{R}^{d\times n_L}$,
$b_{\mathrm{down}}\in\mathbb{R}^{d}$ and $W_{\mathrm{up}}\in\mathbb{R}^{n_L\times d}$ are
trainable.

\begin{lemma}[Unfolding]
\label{lem:unfold}
The corrected network $\mathcal{N}'=\mathcal{N}+\Phi$ of \eqref{eq:adapter} is a feed-forward
ReLU network with one more hidden layer than $\mathcal{N}$, of $n_L+d$ neurons.
\end{lemma}

\begin{proof}[Proof sketch]
Append a hidden layer after $h_L$ with weight
$\left[\begin{smallmatrix}I\\ W_{\mathrm{down}}\end{smallmatrix}\right]$ and bias
$\left[\begin{smallmatrix}0\\ b_{\mathrm{down}}\end{smallmatrix}\right]$, and read it out with
$[\,W_{\mathrm{out}}\mid M\,]$ and $b_{\mathrm{out}}$. Since $h_L\ge0$, the ReLU of the identity
block returns $h_L$ itself, so the output is
$W_{\mathrm{out}}h_L+b_{\mathrm{out}}+M\,\mathrm{ReLU}(W_{\mathrm{down}}h_L+b_{\mathrm{down}})
=\mathcal{N}'$. Goal (G3) follows.
\end{proof}

\subsection{Exact locality and the correctable set}
\label{sec:locality}
We now enforce goal (G2). With $w_p^\top$ the $p$-th row of $W_{\mathrm{down}}$ and $b_p$ the $p$-th
entry of $b_{\mathrm{down}}$, neuron $p\in\{1,\dots,d\}$ has pre-activation $z_p(x)=w_p^\top
h_L(x)+b_p$, affine in the features $h_L$, and is off exactly where
$z_p(x)\le0$. If every $z_p$ stays nonpositive on the features that occur outside $\mathcal{R}$,
every neuron is off there and $\Phi$ vanishes, for any $M$ and $d$.
This neuron-wise condition is sufficient for $\Phi=0$ but not necessary, since active neurons
could cancel through $M$. We impose it because it is convex per neuron.

\begin{definition}[Off-region enclosure and locality set]
\label{def:enclosure}
An off-region enclosure for $\mathcal{N}$ and $\mathcal{R}$ is a set
$\mathcal{H}_{\mathrm{off}}\subseteq\mathbb{R}^{n_L}$ whose convex hull contains the off-region
features, $h_L(\mathcal{X}\setminus\mathcal{R})\subseteq
\operatorname{conv}(\mathcal{H}_{\mathrm{off}})$. Its locality set is
\[
  \Omega(\mathcal{H}_{\mathrm{off}})
  =\{(w,b): w^\top\eta+b\le0, \ \forall\eta\in\mathcal{H}_{\mathrm{off}}\}.
\]
\end{definition}

Enclosing the image of a region instead of computing it exactly is standard in verification, as in
set-based reachability \citep{kochdumper2023polyzono,althoff2021set} and preimage approximation
\citep{zhang2024preimage,sotoudeh2021provable}. The locality set is an intersection of half-spaces in
$(w,b)$ through the origin, hence a closed convex cone. It contains the zero neuron $(0,0)$, whose
ReLU is off everywhere, so the constraint is always satisfiable, with $\Phi=0$.

\begin{theorem}[Locality]
\label{thm:locality}
Let $\mathcal{H}_{\mathrm{off}}$ be an off-region enclosure for $\mathcal{N}$ and $\mathcal{R}$. If
every neuron $(w_p,b_p)$ of the adapter lies in $\Omega(\mathcal{H}_{\mathrm{off}})$, then
$\Phi(x)=0$ for every $x$ with $h_L(x)\in\operatorname{conv}(\mathcal{H}_{\mathrm{off}})$. In
particular $\Phi=0$ on $\mathcal{X}\setminus\mathcal{R}$.
\end{theorem}

\begin{proof}[Proof sketch]
Write $h_L(x)=\sum_i\lambda_i\eta_i$ as a convex combination of points
$\eta_i\in\mathcal{H}_{\mathrm{off}}$. Then $z_p(x)=\sum_i\lambda_i(w_p^\top\eta_i+b_p)\le0$ for every
$p$, as each term is nonpositive on $\Omega(\mathcal{H}_{\mathrm{off}})$. Every ReLU is off, so
$\Phi(x)=0$, and Definition~\ref{def:enclosure} covers $\mathcal{X}\setminus\mathcal{R}$.
\end{proof}

The last statement is goal (G2). The constraint must hold on the whole set, not at off-region samples: a neuron constrained
only at samples can be active between them, and a training penalty can violate the constraints.

Theorem~\ref{thm:locality} also limits what can be corrected inside $\mathcal{R}$. Since the
constraint acts on features, the correction vanishes at every point whose features lie in
$\operatorname{conv}(\mathcal{H}_{\mathrm{off}})$, inside $\mathcal{R}$ as much as outside. Only the
points of $\mathcal{R}$ with features outside that hull can change, and they form the correctable set
\[
  \mathcal{K}(\mathcal{R},\mathcal{H}_{\mathrm{off}})
  =\{x\in\mathcal{R}: h_L(x)\notin\operatorname{conv}(\mathcal{H}_{\mathrm{off}})\}.
\]

\begin{theorem}[Correctable set]
\label{thm:reach}
In the setting of Theorem~\ref{thm:locality}, $\Phi$ vanishes outside
$\mathcal{K}(\mathcal{R},\mathcal{H}_{\mathrm{off}})$ for every $M$ and $d$.
\end{theorem}

\begin{proof}[Proof sketch]
By Theorem~\ref{thm:locality}, $\Phi(x)\neq0$ requires
$h_L(x)\notin\operatorname{conv}(\mathcal{H}_{\mathrm{off}})$ and $x\in\mathcal{R}$. Neither
involves $M$ or $d$.
\end{proof}

The correctable set is fixed by the enclosure alone. Shrinking the hull enlarges the
locality set $\Omega(\mathcal{H}_{\mathrm{off}})$, whose neurons stay off at fewer points, and the
correctable set $\mathcal{K}(\mathcal{R},\mathcal{H}_{\mathrm{off}})$, whose points lie outside
the hull. If
$\mathcal{R}$ is one linear region with all vertices in other linear regions, its features
are convex combinations of off-region ones, and no correction is possible. Boxes that
span many linear regions avoid this case.

\subsection{The locality constraint on demand}
\label{sec:enclosure}
Every guarantee so far holds for any valid enclosure. The construction below works with boxes.
\begin{assumption}[Box setting]
\label{asm:box}
The domain $\mathcal{X}$ is a box, and the selected region $\mathcal{R}$ is a box or a finite
union of the certificate's boxes, so that $\mathcal{X}\setminus\mathcal{R}$ is a finite union of
boxes.
\end{assumption}
The feature images of the vertices of all linear regions outside $\mathcal{R}$ give the smallest
hull, but the number of linear regions grows exponentially with depth \citep{montufar2014number}. Bound propagation
\citep{zhang2018efficient} is cheap but enlarges the hull (Section~\ref{sec:num-scaling}). The
construction below needs neither.

\paragraph{Lazy construction.}
The hull is never needed as a set, only through $\Omega(\mathcal{H}_{\mathrm{off}})$. Exact locality
asks each neuron to be off at every off-region feature, one inequality $w^\top\eta+b\le0$ per
feature, so the constraint set cannot be written down in full. Instead we keep a finite working set
$\mathcal{H}_{\mathrm{off}}$ and grow it one feature at a time. A neuron $(w,b)$ is off everywhere
outside $\mathcal{R}$ if and only if
\[
  \max_{y\in\mathcal{X}\setminus\mathcal{R}}\big(w^\top h_L(y)+b\big)\le0.
\]
Maximising this linear functional of a ReLU network over one box is a bounded mixed-integer linear
program, the exact encoding of mixed-integer verifiers \citep{tjeng2019evaluating}, solved with an
off-the-shelf solver \citep{huangfu2018parallelizing}. Running it on each box of
$\mathcal{X}\setminus\mathcal{R}$ and taking the largest gives an exact separation oracle over the
true off-region set. We write $\textsc{Oracle}(\Phi)$ for one such pass, returning the largest
violation $\mu$ over all neurons and boxes and a point $y^\star$ outside $\mathcal{R}$ attaining it.

The construction starts with no constraints. Each round trains the adapter against the current
$\Omega(\mathcal{H}_{\mathrm{off}})$ and calls the oracle. When $\mu>0$, the returned $y^\star$ lies
outside $\mathcal{R}$ with some neuron on, so $h_L(y^\star)$ joins $\mathcal{H}_{\mathrm{off}}$ as one
new inequality. A single $\mathcal{H}_{\mathrm{off}}$ serves all neurons, since all must be off outside
$\mathcal{R}$. This is an exchange method for a constraint indexed by an infinite set, with the
mixed-integer program as its pessimising oracle \citep{blankenship1976infinitely,mutapcic2009cutting}.
Its convergence results assume a convex inner problem, which is not the case when dealing with ReLU
neural networks, so no termination is claimed, as for counterexample-guided repair \citep{boetius2023robust}. Every system needed $10$ to $20$ rounds
(cap $K=20$).

The working set is not an enclosure: its hull lies inside the true one, so a trained neuron may
violate the constraint. A correction is kept only if the oracle passes within $K$ rounds,
and Theorem~\ref{thm:locality} then applies with the true off-region features as the enclosure. For
$x\in\mathcal{R}$, a linear program decides whether
$h_L(x)\in\operatorname{conv}(\mathcal{H}_{\mathrm{off}})$. A point inside is frozen by every
admissible correction, but one outside may still be frozen, so the measured correctable
fraction is an upper estimate.

\subsection{Training the adapter}
\label{sec:training}
We fit the adapter of \eqref{eq:adapter} to reduce the error on $\mathcal{R}$. Only the new neurons of the adapter are constrained: each $(w_p,b_p)$ must lie in $\Omega(\mathcal{H}_{\mathrm{off}})$,
while $W_{\mathrm{up}}$ is free. We minimise a log-sum-exp surrogate of the largest error over
points sampled from $\mathcal{R}$ by projected gradient descent \citep{parikh2014proximal}, written
$\textsc{Train}(\mathcal{H}_{\mathrm{off}})$, alternating a gradient step with a Euclidean projection
of each neuron back onto $\Omega(\mathcal{H}_{\mathrm{off}})$. The projection is a small quadratic
program that separates into $d$ independent ones, since the neurons do not couple.

Soundness does not depend on the optimiser: Theorem~\ref{thm:locality} constrains the delivered
parameters, which the oracle checks, not how they were obtained, so a correction that passes the oracle is
zero outside $\mathcal{R}$ however well training went. Training may miss the
target $\varepsilon'$, and a failed run does not say whether a better run exists or no admissible
correction succeeds. The floors of Section~\ref{sec:floors} settle one side of it beforehand.

\subsection{Achievability floors}
\label{sec:floors}
In this section, we give two floors, both computable before any training, that bound from
below the error a correction can reach on $\mathcal{R}$. The frozen-point floor comes from
locality: a point of $\mathcal{R}$ whose features lie in $\operatorname{conv}(\mathcal{H}_{\mathrm{off}})$
cannot be moved by any admissible correction, so its error under $\mathcal{N}$ remains, and the
floor is the largest such error over the sampled
points that the linear program of Section~\ref{sec:enclosure} finds frozen. The curvature
floor comes from capacity. Take a segment of length $T$ inside $\mathcal{R}$ along which $h_L$
has $r$ breakpoints, and suppose one component of $f$ has a second derivative along the segment of
constant sign and absolute value at least $\kappa>0$. A correction with $d$ neurons makes
$\mathcal{N}'$ piecewise affine with at most $(r+1)(d+1)$ pieces along the segment, and an affine
piece of length $\ell$ deviates from such a function by at least $\kappa\ell^2/16$, so the error on
$\mathcal{R}$ is at least
\[
  \frac{\kappa T^2}{16\,(r+1)^2(d+1)^2}.
\]
Interval arithmetic on the closed form of $f$ can bound $\kappa$, and $r$ is
counted by a sweep of the activations along the segment. Writing $\varphi(B)$ for the larger of the
two floors, no correction confined to $B$ attains an error below $\varphi(B)$, so a target under
$\varphi(B)$ is rejected before training. The floors only steer the loop, since every
reported bound comes from the certifier, so an optimistic floor costs at most a failed training run. A
floor shows that a target is out of reach but does not predict the error training attains: the
curvature floor is sound but sits $60$ to $2{,}600$ times below what a correction attains, even on a
target built so that curvature would bind.

\subsection{Footprint and certificate inheritance}
\label{sec:footprint}
Because the correction is zero outside $\mathcal{R}$ (goal (G2)), only the boxes that intersect
$\mathcal{R}$, the footprint
$\mathcal{B}_{\mathcal{R}}=\{B\in\mathcal{B}: B\cap\mathcal{R}\neq\emptyset\}$, need re-certification.
All other boxes keep their certificates, so the cost depends on $\mathcal{R}$, not on the network.

\begin{theorem}[Footprint and inheritance]
\label{thm:footprint}
Let $\mathcal{N}'=\mathcal{N}+\Phi$ with every neuron in $\Omega(\mathcal{H}_{\mathrm{off}})$, for an
off-region enclosure $\mathcal{H}_{\mathrm{off}}$. Then
\begin{itemize}
\item[(i)] every box $B\notin\mathcal{B}_{\mathcal{R}}$ keeps its bound verbatim:
  it satisfies $\sup_{x\in B\cap\mathcal{X}}\|f(x)-\mathcal{N}'(x)\|_\infty\le\varepsilon_B$.
\item[(ii)] re-certifying only $\mathcal{B}_{\mathcal{R}}$ yields a box
  certificate for $(\mathcal{N}',f)$.
\item[(iii)] the number of re-certifications is $|\mathcal{B}_{\mathcal{R}}|$, set by
  $\mathcal{R}$ and the certificate's granularity, and independent of the size of $\mathcal{N}$ and of
  the number of other boxes.
\end{itemize}
\end{theorem}

\begin{proof}[Proof sketch]
(i) A box outside the footprint lies in $\mathcal{X}\setminus\mathcal{R}$, where $\Phi=0$ by
Theorem~\ref{thm:locality}, so $\mathcal{N}'=\mathcal{N}$ on it and the old bound holds. (ii) The boxes
still cover $\mathcal{X}$, and each carries a valid bound for $\mathcal{N}'$, by (i) or by
re-certification. (iii) Whether $B\in\mathcal{B}_{\mathcal{R}}$ depends only on $B$ and $\mathcal{R}$.
\end{proof}

By Lemma~\ref{lem:unfold}, the certifier that produced $\mathcal{C}$ accepts $\mathcal{N}'$, which
stays simple enough to analyse. By continuity, $\Phi$ also vanishes on the boundary
of $\mathcal{R}$, so the footprints we report, including boxes that intersect $\mathcal{R}$ only there,
are upper bounds. Only the floors (Section~\ref{sec:floors}) use sampling.

\subsection{Reducing the global bound}
\label{sec:minimax}
The footprint theorem lets us lower $\varepsilon_{\mathcal{C}}=\max_{B\in\mathcal{B}}\varepsilon_B$,
attained at a worst box, one worst box at a time.

\begin{proposition}[Minimax refinement]
\label{prop:minimax}
Consider the loop of Algorithm~\ref{alg:refine}. At each step it picks a worst box\footnote{A box $B$ with $\varepsilon_B=\varepsilon_{\mathcal{C}}$.}
$B^\star$, applies the local correction of the previous subsections to it with a step target
$\varepsilon'$ obeying $\varphi(B^\star)\le\varepsilon'<\varepsilon_{B^\star}$, re-certifies
the boxes that intersect $B^\star$, and inherits the rest. Then
\begin{itemize}
\item[(i)] every step of Algorithm~\ref{alg:refine} is sound and re-certifies only the boxes that intersect $B^\star$.
\item[(ii)] $\varepsilon_{\mathcal{C}}$ never increases, and an accepted step strictly lowers it
  when $B^\star$ is the only worst box.
\item[(iii)] for non-overlapping boxes, $\varepsilon_{\mathcal{C}}\ge\max_B\varphi(B)$ throughout, and reaching this value
  requires lowering every bound above it down to it.
\end{itemize}
\end{proposition}

\begin{proof}[Proof sketch]
(i) is Theorem~\ref{thm:footprint} with $\mathcal{R}=B^\star$. (ii) An accepted step lowers
$\varepsilon_{B^\star}$ and raises no other bound, and a rejected step changes nothing. If $B^\star$ is
the only box attaining the maximum, lowering its bound lowers the maximum. (iii) Every certified bound
is at least the true error on its box, which is at least the floor of that box.
\end{proof}

With several tied worst boxes, a step may lower one of them and leave
$\varepsilon_{\mathcal{C}}$ unchanged, and the loop need not reach $\max_B\varphi(B)$
(Section~\ref{sec:algorithm}). A step may also correct several boxes. Taking $\mathcal{R}=\mathcal{X}$ is
global fine-tuning: there is no off-region, no locality constraint, and every box is
re-certified.

\subsection{The refinement algorithm}
\label{sec:algorithm}
In Algorithm~\ref{alg:refine}, a correction is accepted only if the certified bound of the worst
box falls and no other bound rises. Otherwise $\mathcal{N}$ is unchanged, and the step can be retried
with more neurons or a larger selected region. The loop stops when no worst box improves. As for
counterexample-guided repair \citep{boetius2023robust}, it is not guaranteed to terminate at
$\max_B\varphi(B)$ when training fails above the floor (Section~\ref{sec:num-single}). Each step attaches its adapter to the
frozen $h_L$, so corrections accumulate side by side rather than stacking. Corrections on boxes
with disjoint interiors sum, since each vanishes on the others, and their adapters unfold into a
single added layer, so $\mathcal{N}'$ has one hidden layer more than $\mathcal{N}$
whatever the number of corrections.

\section{Numerical Results}
\label{sec:numerical}
For each system we train a ReLU network $\mathcal{N}$, certify it into a box certificate
$\mathcal{C}$ with global bound $\varepsilon_{\mathcal{C}}$, and correct it locally. Certification uses \citet{mathiesen2025certified} throughout, applied unchanged to $\mathcal{N}'$
by Lemma~\ref{lem:unfold}. Unless stated otherwise, $\mathcal{N}$ is a $[24,24]$ ReLU network, so
$n_L=24$, and the adapter has $d=16$ neurons. Each $\varepsilon_B$ is the tightest target the certifier accepts on that
box, located by bisection, and $\varepsilon_{\mathcal{C}}=\max_B\varepsilon_B$. A query is one
call of the certifier on one box at one target. Every correction below passed the oracle of
Section~\ref{sec:enclosure} within the round cap, at a solver tolerance of $10^{-6}$ that leaves a
change below $5\times10^{-7}$ outside $\mathcal{R}$.

\subsection{Refining a region, then the whole certificate}
\label{sec:num-single}

\begin{figure*}[t]
\centering
\includegraphics[width=\textwidth]{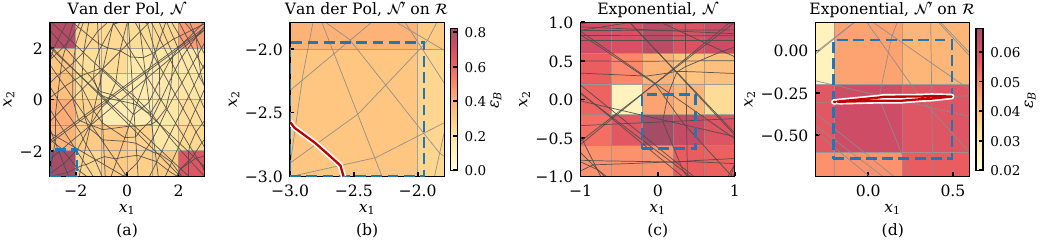}
\caption{Local refinement on Van der Pol and Exponential, with $\mathcal{R}$ dashed. Boxes are
shaded by $\varepsilon_B$ over the grey linear-region tiling. (a), (c) Certificate of $\mathcal{N}$.
(b), (d) Certificate of $\mathcal{N}'$ zoomed on $\mathcal{R}$. The red facets added by the
correction lie only inside $\mathcal{R}$.}
\label{fig:exp1}
\end{figure*}

We first refine a single region end to end. The map $f$ describes the dynamics of a Van der Pol
oscillator on $\mathcal{X}=[-3,3]^2$, $f(x)=(x_2,\ \mu(1-x_1^2)x_2-x_1)^{\top}$ with $\mu=1$, and the base network
$\mathcal{N}$ is certified over a $6\times6$ grid with global bound
$\varepsilon_{\mathcal{C}}=0.822$. The certified bound is largest in the lower-left corner
(Figure~\ref{fig:exp1}(a)), where the map $f$ is stiffest. We take $\mathcal{R}=[-3,-1.95]^2$, a
square around that corner that intersects four boxes.

The locality constraint is built in $13$ rounds with a working set of $12$ features. The
correctable fraction (Section~\ref{sec:enclosure}), the share of a $120\times120$ grid of
$\mathcal{R}$ whose features lie outside the hull of the working set, is $1.00$ and the floor is
$\varphi(\mathcal{R})\approx1.6\times10^{-4}$, so the floors do not rule out a reduction. The
correction lowers the certified bound of the corner box centred at $(-2.5,-2.5)$ from $0.822$
to $0.316$, a reduction of $62\%$ (goal (G1)). Over three seeds with disjoint restart windows, this
box certifies between $0.286$ and $0.316$. Goal (G2) is checked on the output side: a
mixed-integer maximisation of $\|\mathcal{N}'-\mathcal{N}\|_\infty$ over
$\mathcal{X}\setminus\mathcal{R}$ returns exactly $0$ in $24$ seconds ($8$ programs: $2$ boxes cover
$\mathcal{X}\setminus\mathcal{R}$, each with $2$ outputs and $2$ signs).
Figure~\ref{fig:exp1}(b) shows this on the geometry: the tiling of $\mathcal{N}'$ gains facets
only inside $\mathcal{R}$, and only one of the $16$ adapter neurons is active there.

Re-certification covers only the four boxes that intersect $\mathcal{R}$
(Theorem~\ref{thm:footprint}). The other $32$ keep their bounds with no certifier call.
Re-certifying the four takes $1{,}893$ queries, against $16{,}109$ for a full
re-certification of $\mathcal{N}'$ on all $36$ boxes, and lowers the global bound to $0.774$, with
nothing outside $\mathcal{R}$ getting looser. The value $0.774$ is held by the opposite
corner box $(-2.5,2.5)$, which $\mathcal{R}$ does not intersect. The largest bound over the
footprint, $0.393$, is held by the neighbour $(-2.5,-1.5)$, which keeps its bound.

\label{sec:num-minimax}
The global bound is set by a single box, so we lower it by correcting the worst boxes of the
same network one at a time with Algorithm~\ref{alg:refine}. Each correction is an adapter
on the frozen features, taking one box as its region. The four worst boxes
are the corners, so the corrections compose as in Section~\ref{sec:algorithm}, and
$\mathcal{N}'$ is $[24,24,88]$. The global bound falls worst-first, $0.822\to0.774\to0.664\to0.455\to0.416$, each corrected box
reaching a bound between $0.173$ and $0.324$. Each step re-certifies the four boxes of its
footprint and inherits the other $32$. Over the four steps, $16$ distinct boxes are re-certified
($9{,}266$ queries), and the other $20$ are never re-certified. The reduction stops at $0.416$,
on the edge box centred at $(-2.5,-0.5)$, where no admissible adapter lowers the bound at all
although its correctable fraction is $1$. What blocks it is neuron-wise locality: the same
adapter trained without the projection reaches a sampled error of $0.30$, against $0.41$ under the
constraint, so the frozen features can express a better correction. Correctability is pointwise
(Theorem~\ref{thm:reach}): each point of $\mathcal{R}$ has some admissible neuron active at it, but a
single $d$-neuron adapter may fail to realise the correction across the whole box. Over the
corners, this price of neuron-wise locality is $0.00$ to $0.12$.

\subsection{Comparison with baselines}
\label{sec:num-baselines}

We compare against the usual way to lower the error on a region, changing the network by global
fine-tuning of all weights or by last-layer fine-tuning. Each is given its best chance and refits the base network on the whole
domain with $\mathcal{R}$ up-weighted, with the same region and $6\times6$ grid as
Section~\ref{sec:num-single}. A third variant adds a
penalty on $\|\mathcal{N}'-\mathcal{N}\|$ at samples outside $\mathcal{R}$, with the best of four
weights reported. Because a change to shared weights invalidates every box, each fine-tuned
network is re-certified on all boxes.

\begin{table}[t]
\centering
\small
\setlength{\tabcolsep}{3.5pt}
\begin{tabular}{@{}lccrrc@{}}
\toprule
 & \multicolumn{2}{c}{bound} & \multicolumn{2}{c}{re-certified} & looser \\
\cmidrule(lr){2-3}\cmidrule(lr){4-5}
method & $\varepsilon_{\mathcal{C}}$ & on $\mathcal{R}$ & boxes & queries & off $\mathcal{R}$ \\
\midrule
base network & $0.822$ & $0.822$ & & & \\
certifier only & $0.812$ & $0.812$ & $1$ & $166$ & $0$ \\
ours & $0.774$ & $0.393$ & $4$ & $1{,}893$ & $0$ \\
global fine-tuning & $0.959$ & $0.604$ & $36$ & $16{,}333$ & $15$ \\
{\ }+ locality penalty & $0.784$ & $0.732$ & $36$ & $15{,}676$ & $19$ \\
last-layer fine-tuning & $0.836$ & $0.823$ & $36$ & $14{,}194$ & $24$ \\
\bottomrule
\end{tabular}
\caption{Baselines on the Van der Pol corner, with the same base network, $\mathcal{R}$ and grid.
``On $\mathcal{R}$'' is the largest certified bound over the four boxes that intersect
$\mathcal{R}$. The last column counts boxes outside $\mathcal{R}$ whose bound gets looser.}
\label{tab:baselines}
\end{table}

The certifier-only baseline changes no network. Each $\varepsilon_B$ combines the true
error with the certifier's slack, so a larger certification budget might lower the bound on its own. The
worst box is sampled at $0.803$ against a certified $0.822$, so at most $0.019$ is slack, and
a ten-fold larger split cap reaches $0.812$. More certification reduces this slack,
$2\%$ of the bound, while refinement reduces the error and takes the box to $0.316$.

Since $\varepsilon_{\mathcal{C}}$ is a maximum over boxes, a change helps only if it improves
the worst box without pushing another above it (Table~\ref{tab:baselines}). Global fine-tuning
lowers the bound on $\mathcal{R}$ to $0.604$ but loosens $15$ boxes outside it, one of which
becomes the new worst box at $0.959$. Last-layer fine-tuning cannot reduce $\mathcal{R}$ at all and
still loosens $24$ boxes. The certifier alone and the penalised fine-tuning lower the global
bound to $0.812$ and $0.784$, and ours lowers it most, to $0.774$, set by the opposite corner.
Among the methods that change the network, ours is the only one that leaves it unchanged outside
$\mathcal{R}$, so the other $32$ boxes keep their certificates (goal (G2)). It re-certifies with $1{,}893$ queries
against $14{,}194$ to $16{,}333$ for the fine-tunings, a gap that widens with more boxes
(Section~\ref{sec:num-scaling}).

\subsection{Cost and scaling}
\label{sec:num-scaling}
\label{sec:num-enclosure}

\paragraph{Number of boxes.}
Table~\ref{tab:grid} certifies the same correction, with the same $\mathcal{N}$, $\mathcal{N}'$ and
$\mathcal{R}$, on finer grids. The global bound after correction is $0.774$ on every grid, and no box
outside $\mathcal{R}$ gets looser. The footprint grows with the number of boxes that cover $\mathcal{R}$, and
a full re-certification with the number of all boxes, so the ratio of their queries grows from $8.5$
to $19$. The fraction of boxes re-certified falls from $11\%$ to $3.5\%$, toward the
volume fraction of $\mathcal{R}$, $3.1\%$. Building the correction takes $1{,}569$ seconds, once per
region. With that cost included, a correction is slower than a full re-certification on $36$ boxes,
takes about the same time on $576$, and takes about half the time on $2{,}304$. Both sides are timed on one core,
and the full re-certification counts certification only, with no retraining. We claim fewer
re-certified boxes and certifier queries, not a lower total cost than re-running the synthesis loop of
\citet{abate2022neural} at a smaller target.

\begin{table}[t]
\centering
\small
\setlength{\tabcolsep}{3.5pt}
\begin{tabular}{@{}rrrrrr@{}}
\toprule
 & & \multicolumn{2}{c}{queries} & \multicolumn{2}{c}{seconds} \\
\cmidrule(lr){3-4}\cmidrule(lr){5-6}
boxes & footprint & ours & full & ours & full \\
\midrule
$36$ & $4$ & $1{,}893$ & $16{,}109$ & $1{,}631$ & $530$ \\
$576$ & $25$ & $3{,}723$ & $61{,}121$ & $1{,}673$ & $1{,}674$ \\
$2{,}304$ & $81$ & $6{,}497$ & $125{,}702$ & $1{,}755$ & $3{,}504$ \\
\bottomrule
\end{tabular}
\caption{One Van der Pol correction on three grids. ``Ours'' re-certifies the footprint, and its
time includes the $1{,}569$\,s of building the correction. ``Full'' re-certifies every box.}
\label{tab:grid}
\end{table}

\paragraph{Input dimension.}
On benchmarks of \citet{mathiesen2025certified} from two to seven dimensions, each abstracted by
a $[24,24]$ network with $\mathcal{R}$ a corner box, the lazy construction keeps a correctable
fraction of $1.00$, with $12$ to $19$ features and $13$ to $20$ rounds. Bound propagation
(Section~\ref{sec:enclosure}) is sound, but its fraction falls past two dimensions from $0.75$ to at most $0.02$ (CROWN)
and to $0$ (interval). Adding $50{,}000$ random off-region features to our working set lowers these
upper estimates to $0.99$ and $0.96$ in three and four dimensions, and not at all elsewhere. The
construction takes $412$ seconds in two dimensions and $3{,}718$ in seven. The round count stays
flat, so the growth is per round, from about $32$ to $186$ seconds. Locality
also confines the growth of the certifier's cost to the footprint.

\paragraph{Network size and scope.}
On Van der Pol, a construction round takes $10$ seconds for a $[16,16]$ network and $31$ for
$[24,24]$. For $[48,48]$, a separation program carries $80$ binary variables, one per unstable ReLU,
against $40$, and is not proved optimal within its $60$-second limit, so the construction aborts
rather than deliver an unproved correction, although the certifier certifies this network in
$1{,}276$ seconds. The method is thus evaluated end to end up to three dimensions, on $[24,24]$
networks and up to $2{,}304$ boxes, and the locality constraint up to seven. As the dimension grows,
a region of fixed relative side covers a vanishing fraction of the domain, so the footprint shrinks
relative to the certificate while each separation program grows harder.

\subsection{Other systems}
\label{sec:num-breadth}
We run the same pipeline on five further benchmarks of \citet{mathiesen2025certified} up to three
dimensions, each abstracted by a $[24,24]$ network, certified on a $5\times5$ or $3\times3\times3$
grid, and refined once on a region over its largest sampled error (Table~\ref{tab:breadth}). On every
system the correction passes the oracle, the measured change outside $\mathcal{R}$ is $0$, and the
certified bound moves only on the footprint. On VortexShedding3D the sampled error on $\mathcal{R}$ falls only from
$0.0233$ to $0.0228$, and the certified bound does not move. On SteamGovernor, the full loop of
Algorithm~\ref{alg:refine} lowers the global bound $0.120\to0.112\to0.094$ in two steps, which
re-certify $8$ and $12$ of the $27$ boxes ($1{,}847$ and $2{,}860$ queries) with a measured change of
$0$ outside $\mathcal{R}$. A third step leaves its box at $0.094$, and the loop stops. Each footprint is then a large share
of the $27$ boxes, as on the $36$-box grid of Table~\ref{tab:grid}.

\begin{table}[t]
\centering
\small
\setlength{\tabcolsep}{4pt}
\begin{tabular}{@{}lccccr@{}}
\toprule
 & & \multicolumn{2}{c}{$\varepsilon_{\mathcal{C}}$} & & \\
\cmidrule(lr){3-4}
system & $n$ & before & after & footprint & queries \\
\midrule
JetEngine & $2$ & $0.047$ & $0.041$ & $2/25$ & $144$ \\
Exponential & $2$ & $0.068$ & $0.065$ & $9/25$ & $765$ \\
Sine2D & $2$ & $0.056$ & $0.052$ & $6/25$ & $622$ \\
SteamGovernor & $3$ & $0.120$ & $0.112$ & $1/27$ & $189$ \\
VortexShedding3D & $3$ & $0.029$ & $0.029$ & $1/27$ & $54$ \\
\bottomrule
\end{tabular}
\caption{One correction on each of five further systems. The footprint column gives the
boxes re-certified out of all boxes.}
\label{tab:breadth}
\end{table}

\paragraph{An interior region.}
In the previous examples, $\mathcal{R}$ lies on the boundary of $\mathcal{X}$. The
Exponential example has $f(x)=(-\sin(e^{x_2^3+1})-x_2^2,\ -x_1)^\top$ on $\mathcal{X}=[-1,1]^2$, and
its region $\mathcal{R}=[-0.205,0.495]\times[-0.639,0.061]$ lies inside the domain and intersects $9$ of the $25$ boxes (Figure~\ref{fig:exp1}(c), (d)). The worst box, centred at $(0,-0.4)$, certifies $0.068\to0.062$, and
its neighbour $(0.4,-0.4)$ certifies $0.063\to0.059$. The global bound is $0.065$, held by the box
$(0,0.8)$ outside $\mathcal{R}$.

\paragraph{Limitations.}
\label{sec:num-limits}
The method needs a localized defect: a uniform error has no worst box and would have to be
corrected everywhere. How much a box can improve depends on the faces it shares with the rest of the
domain. The correction vanishes on them by continuity, so the error of $\mathcal{N}$ there is a floor
for the box. A corner box of the Van der Pol example shares two faces, an edge box three and an interior
box four. The interior box $(-0.5,-1.5)$ has error $0.286$ on its shared faces against
$\varepsilon_B=0.315$, which leaves little to gain, and does not improve. On the Exponential example, that error is $0.058$, below the bound of
$0.068$, and the interior region improves. Soundness holds for any $\mathcal{R}$
(Theorems~\ref{thm:locality} and~\ref{thm:footprint}). The approach inherits the guarantees and
the cost of its certifier.

\section{Conclusion}
A bottleneck adapter whose correction vanishes outside a selected region lowers the certified
bound of a neural abstraction there. Every other box keeps its certificate, and the same certifier
re-certifies only the footprint. Floors show in advance when a target is out of
reach, and correcting the worst box in turn lowers the global bound. Keeping the
correctable set from thinning as the dimension grows remains open. The separation programs of
Section~\ref{sec:enclosure} are independent across neurons and boxes, so they parallelise. Future
work includes a downstream verification case study and adaptive choices of the adapter layer, the
region and the grouping of boxes.

\section*{Ethical Statement}
This work involves no human subjects or personal data, and its benchmarks are published
dynamical systems \citep{mathiesen2025certified}. A tighter certified bound on a neural abstraction
strengthens the safety properties that can be proved for a nonlinear system through it, and local
refinement obtains it without retraining the network or re-certifying every box. Like any
certification method, it can also be used to claim more confidence than a certificate supports. A
certificate holds only for the function, the domain and the boxes it was issued for: a model of the
dynamics that departs from the physical system, or operation outside the certified domain, voids the
guarantee. Its soundness also rests on the certifier it builds on. Assumption~\ref{asm:box} and the
Limitations paragraph of Section~\ref{sec:num-breadth} state its scope.

\bibliography{aaai2027}

\clearpage
\counterwithin{table}{section}
\counterwithin{lemma}{section}
\counterwithin{proposition}{section}
\counterwithin{corollary}{section}
\counterwithin{assumption}{section}
\counterwithin{remark}{section}
\counterwithin{equation}{section}
\section*{Technical Appendix}
\noindent A number without a letter (Theorem~1, Section~5.3, Table~2) refers to the main text, and a
number with a letter to this appendix.
Appendix~\ref{app:proofs} gives the proofs, Appendix~\ref{app:method} the details of the method,
Appendix~\ref{app:setup} the experimental setup, and Appendix~\ref{app:results} the measurements
behind the numbers the paper quotes.

\appendix

\section{Proofs}
\label{app:proofs}
We use the notation of the paper. Every box has a nonempty interior, $\inter$ and $\cl$ denote
interior and closure, and $z_p(x)=w_p^\top h_L(x)+b_p$ is the pre-activation of adapter neuron $p$.
A correction is accepted for $\R$ when the oracle of Section~5.3 proves
\begin{equation}
\label{eq:accept}
  z_p(y)\le0,\quad \forall y\in\X\setminus\R,\ \forall p\in\{1,\dots,d\}.
\end{equation}
Its neurons then lie in $\Omega(h_L(\X\setminus\R))$, and $h_L(\X\setminus\R)$ is an off-region
enclosure (Definition~3), so Theorems~1 to~3 apply with this enclosure.
Appendix~\ref{app:oracle} covers the solver tolerance.

\begin{proof}[Proof of Lemma~1 (Unfolding)]
Append after $h_L$ a hidden layer of $n_L+d$ neurons with weight
$\left[\begin{smallmatrix}I_{n_L}\\ W_{\mathrm{down}}\end{smallmatrix}\right]$ and bias
$\left[\begin{smallmatrix}0\\ b_{\mathrm{down}}\end{smallmatrix}\right]$, and read it out with
$[\,W_{\mathrm{out}}\mid M\,]$ and $b_{\mathrm{out}}$. Since $h_L\ge0$ componentwise,
$\mathrm{ReLU}(h_L)=h_L$, so the new layer outputs
$\big(h_L,\mathrm{ReLU}(W_{\mathrm{down}}h_L+b_{\mathrm{down}})\big)$ and the readout returns
$W_{\mathrm{out}}h_L+b_{\mathrm{out}}+M\,\mathrm{ReLU}(W_{\mathrm{down}}h_L+b_{\mathrm{down}})
=\N+\Phi$. The layers up to $h_L$ are those of $\N$, so $\N'$ is a feed-forward ReLU network.
\end{proof}

\begin{proof}[Proof of Theorem~1 (Locality)]
Let $h_L(x)=\sum_i\lambda_i\eta_i$ with $\lambda_i\ge0$, $\sum_i\lambda_i=1$ and
$\eta_i\in\Hoff$. For every neuron $p$,
$z_p(x)=\sum_i\lambda_i(w_p^\top\eta_i+b_p)\le0$, since each bracket is nonpositive on
$\Omega(\Hoff)$. Every ReLU of the adapter is off at $x$, so $\Phi(x)=0$. By Definition~3,
every $x\in\X\setminus\R$ satisfies $h_L(x)\in\conv(\Hoff)$.
\end{proof}

\begin{proof}[Proof of Theorem~2 (Correctable set)]
If $\Phi(x)\neq0$, Theorem~1 gives $x\in\R$ and $h_L(x)\notin\conv(\Hoff)$, so
$x\in\mathcal{K}(\R,\Hoff)$. Neither condition involves $M$ or $d$.
\end{proof}

\begin{corollary}[Monotonicity]
\label{cor:mono}
A larger hull shrinks the locality set and the correctable set: if
$\conv(\Hoff^1)\subseteq\conv(\Hoff^2)$, then
\[
  \Omega(\Hoff^2)\subseteq\Omega(\Hoff^1)\ \text{ and }\
  \mathcal{K}(\R,\Hoff^2)\subseteq\mathcal{K}(\R,\Hoff^1).
\]
\end{corollary}

\begin{proof}
An affine function is nonpositive on a set if and only if it is nonpositive on its convex hull. A
pair $(w,b)$ nonpositive on $\conv(\Hoff^2)$ is therefore nonpositive on $\conv(\Hoff^1)$. A point
whose features lie outside $\conv(\Hoff^2)$ lies outside $\conv(\Hoff^1)$.
\end{proof}

The next lemma extends locality to the boundary of $\R$. Corollary~\ref{cor:strict},
Proposition~\ref{prop:compose} and Corollary~\ref{cor:linreg} follow from it.

\begin{lemma}[Closure]
\label{lem:closure}
For an accepted correction, $z_p\le0$ for every $p$ and $\Phi=0$ on $\cl(\X\setminus\R)$.
\end{lemma}

\begin{proof}
Each $z_p$ is continuous and nonpositive on $\X\setminus\R$ by~\eqref{eq:accept}, hence on its
closure, where every ReLU of the adapter is then off.
\end{proof}

\begin{corollary}[Strict footprint]
\label{cor:strict}
Let $\R$ be a finite union of boxes and $B\subseteq\X$ a box that does not intersect
$\inter\R$. Then an accepted correction vanishes on $B$, and $B$ keeps its bound without
re-certification.
\end{corollary}

\begin{proof}
A finite union of boxes is the closure of its interior. If some $y\in\inter B$ lay in $\R$, the
neighbourhood $\inter B$ of $y$ would intersect $\inter\R$, which is excluded. Hence
$\inter B\subseteq\X\setminus\R$ and $B=\cl(\inter B)\subseteq\cl(\X\setminus\R)$, where $\Phi=0$
by Lemma~\ref{lem:closure}.
\end{proof}

Only boxes that intersect $\inter\R$ can change, and the footprint $\mathcal{B}_{\R}$ of
Theorem~3 also contains the boxes that intersect $\R$ only on its boundary. The footprints we
report use $\mathcal{B}_{\R}$, as stated in Section~5.6. On the first step of the Van der Pol
loop, re-certifying the corrected box alone takes $632$ queries against $2{,}120$ for its
footprint of four boxes and returns the same bound, $0.2879$.

\begin{proof}[Proof of Theorem~3 (Footprint and inheritance)]
(i) If $B\notin\mathcal{B}_{\R}$, then $B\cap\X\subseteq\X\setminus\R$, where $\Phi=0$ by
Theorem~1. So $\N'=\N$ on $B\cap\X$, and
$\sup_{B\cap\X}\|f-\N'\|_\infty=\sup_{B\cap\X}\|f-\N\|_\infty\le\varepsilon_B$.
(ii) The boxes still cover $\X$, and each carries a valid bound for $\N'$, by (i) outside the
footprint and by re-certification on it. (iii) Membership in $\mathcal{B}_{\R}$ depends only on
$B$ and $\R$.
\end{proof}

\begin{proposition}[Composition]
\label{prop:compose}
Let $\R_1,\dots,\R_k$ be finite unions of boxes with pairwise disjoint interiors, and let
$\Phi_\ell$, with $d_\ell$ neurons, be accepted for $\R_\ell$. Then
$\N'=\N+\sum_\ell\Phi_\ell$
\begin{itemize}
\item[(i)] equals $\N$ on $\X\setminus\bigcup_\ell\R_\ell$ and $\N+\Phi_\ell$ on each $\R_\ell$,
\item[(ii)] is a feed-forward ReLU network with one more hidden layer than $\N$, of
  $n_L+\sum_\ell d_\ell$ neurons,
\item[(iii)] has footprint $\bigcup_\ell\mathcal{B}_{\R_\ell}$.
\end{itemize}
\end{proposition}

\begin{proof}
(i) Each $\Phi_\ell$ vanishes outside $\R_\ell$ by Theorem~1. For $j\neq\ell$, $\inter\R_\ell$
does not intersect $\R_j$, by the argument of Corollary~\ref{cor:strict}, so
$\R_\ell=\cl(\inter\R_\ell)\subseteq\cl(\X\setminus\R_j)$ and $\Phi_j=0$ on $\R_\ell$ by
Lemma~\ref{lem:closure}. (ii) Stack the weights of Lemma~1 as
$\left[\begin{smallmatrix}I\\ W^1_{\mathrm{down}}\\ \vdots\\ W^k_{\mathrm{down}}\end{smallmatrix}\right]$
and read out with $[\,W_{\mathrm{out}}\mid M_1\mid\cdots\mid M_k\,]$. (iii) By (i), $\N'=\N$
on every box that intersects no $\R_\ell$, and Theorem~3(i) applies to it.
\end{proof}

The certificate boxes of a grid have pairwise disjoint interiors, so the corrections of the
worst-first loop compose. The four Van der Pol corrections give $24+4\times16=88$ neurons, the
network $[24,24,88]$ of Section~6.1.

\begin{corollary}[A single linear region]
\label{cor:linreg}
Let $\R\subseteq\X$ be a polytope on which $h_L$ is affine and whose vertices lie in
$\cl(\X\setminus\R)$, as for a linear region whose vertices all belong to other linear regions.
Then every accepted correction vanishes on $\R$.
\end{corollary}

\begin{proof}
By Lemma~\ref{lem:closure}, $z_p\le0$ at every vertex. Each $z_p$ is affine on $\R$, and every point
of $\R$ is a convex combination of its vertices, so $z_p\le0$ on $\R$.
\end{proof}

\paragraph{Floors.}
The two floors of Section~5.5 are Propositions~\ref{prop:frozen} and~\ref{prop:curv}.

\begin{proposition}[Frozen-point floor]
\label{prop:frozen}
Let $H\subseteq h_L(\X\setminus\R)$ be finite and $x\in\R$ with $h_L(x)\in\conv(H)$. Every
accepted correction satisfies $\Phi(x)=0$, hence
$\sup_{x'\in\R}\|f(x')-\N'(x')\|_\infty\ge\|f(x)-\N(x)\|_\infty$.
\end{proposition}

\begin{proof}
By~\eqref{eq:accept} each $z_p$ is nonpositive on $H$, hence on $\conv(H)$ as in the proof of
Theorem~1. So $\Phi(x)=0$ and $\N'(x)=\N(x)$.
\end{proof}

The working set satisfies $\Hoff\subseteq h_L(\X\setminus\R)$, since every feature it receives is
$h_L(y^\star)$ with $y^\star\in\X\setminus\R$. A point the linear program of
Appendix~\ref{app:lp} finds frozen is therefore frozen for every accepted correction.

\begin{assumption}[Smoothness]
\label{asm:smooth}
Each component of $f$ is twice continuously differentiable on $\X$.
\end{assumption}

Assumption~\ref{asm:smooth} is used only by the curvature floor. The method itself needs only
Assumption~1.

\begin{proposition}[Curvature floor]
\label{prop:curv}
Under Assumption~\ref{asm:smooth}, let $\gamma(t)=x_0+tu$, $t\in[0,T]$, with $\|u\|_2=1$, be a
segment in $\R$ along which $h_L$ has $r$ breakpoints. If some component satisfies
$\frac{d^2}{dt^2}f_j(\gamma(t))\ge\kappa>0$ on $[0,T]$ (or $\le-\kappa$ throughout), then every
correction with $d$ neurons satisfies
\[
  \sup_{x\in\R}\|f(x)-\N'(x)\|_\infty\ \ge\ \frac{\kappa T^2}{16\,(r+1)^2(d+1)^2}.
\]
\end{proposition}

\begin{lemma}[Pieces along a segment]
\label{lem:pieces}
Along $\gamma$, $t\mapsto\N'(\gamma(t))$ is piecewise affine with at most $(r+1)(d+1)$ pieces.
\end{lemma}

\begin{proof}
The $r$ breakpoints split $[0,T]$ into $r+1$ intervals on which $h_L\circ\gamma$ is affine. On
each, $\N$ and every $z_p$ are affine, so each $\mathrm{ReLU}(z_p)$ adds at most one breakpoint,
and the interval splits into at most $d+1$ pieces on which $\N'$ is affine.
\end{proof}

\begin{lemma}[Affine floor on an interval]
\label{lem:affine}
If $g\in C^2([\alpha,\beta])$ has $g''\ge\kappa>0$, then $\sup_{[\alpha,\beta]}|g-a|\ge
\kappa(\beta-\alpha)^2/16$ for every affine $a$.
\end{lemma}

\begin{proof}
Let $\psi=g-a$, $m=(\alpha+\beta)/2$ and $s=(\beta-\alpha)/2$. Since $a''=0$, Taylor's formula
with integral remainder gives
\begin{align*}
  &\psi(m+s)+\psi(m-s)-2\psi(m)\\
  &\quad=\int_0^s(s-v)\big[g''(m+v)+g''(m-v)\big]\,dv\ge\kappa s^2.
\end{align*}
The left side is at most $4\sup|\psi|$, so $\sup|\psi|\ge\kappa s^2/4=\kappa(\beta-\alpha)^2/16$
\citep{devore1993constructive}.
\end{proof}

\begin{proof}[Proof of Proposition~\ref{prop:curv}]
By Lemma~\ref{lem:pieces}, $[0,T]$ splits into $Q\le(r+1)(d+1)$ intervals on which
$\N'_j\circ\gamma$ is affine, and the longest has length at least $T/Q$. On it,
Lemma~\ref{lem:affine}, applied to $f_j\circ\gamma$ (or to $-f_j\circ\gamma$), gives
$\sup|f_j-\N'_j|\ge\kappa T^2/(16Q^2)$, and $\|f-\N'\|_\infty$ dominates its $j$-th component.
\end{proof}

\begin{proof}[Proof of Proposition~1 (Minimax refinement)]
(i) Each step is Theorem~3 with $\R=B^\star$. (ii) An accepted step lowers $\varepsilon_{B^\star}$
and raises no bound, by the acceptance rule of Section~5.8, and a rejected step changes nothing, so
$\varepsilon_{\mathcal{C}}$ never increases. If $B^\star$ is the only worst box, every other bound is
below $\varepsilon_{\mathcal{C}}$ before the step and stays so, and $\varepsilon_{B^\star}$ falls
below it, so the maximum falls. (iii) The boxes do not overlap, meaning their interiors are pairwise
disjoint, as on every grid of Section~6. By Proposition~\ref{prop:compose}, on a box $B$ the network is $\N$ plus the
corrections whose region is $B$, all accepted for $B$. Propositions~\ref{prop:frozen}
and~\ref{prop:curv}, the latter with $d$ the total number of their neurons, bound the true error on
$B$ below by $\varphi(B)$, and $\varepsilon_B$ is at least that error. Since
$\varepsilon_{\mathcal{C}}=\max_B\varepsilon_B$, it equals $\max_B\varphi(B)$ only if every bound
above this value has come down to it.
\end{proof}

\section{Method details}
\label{app:method}

\subsection{An example of the lazy construction}
\label{app:example}
Take $n_L=2$, so a neuron is a pair $(w,b)$ with $w\in\mathbb{R}^2$. Let the features of
$\X\setminus\R$ fill the square $[0,1]^2$, and let the features of $\R$ reach $\eta^\star=(2,0)$.
With $\Hoff=\emptyset$, training may return $w=(1,1)$, $b=-1$, which is on at $\eta^\star$ but
also at $(1,1)$, a feature of $\X\setminus\R$. The oracle returns $\mu=1$ at $y^\star$ with
$h_L(y^\star)=(1,1)$, which enters $\Hoff$ as the inequality $w_1+w_2+b\le0$. The next round may
return $w=(1,-1)$, $b=-1$, with $z(\eta^\star)=1>0$ and $z\le0$ on $[0,1]^2$. The oracle finds no
violation, and one inequality stands for the whole square. Scaling $(w,b)$ by any $t>0$ preserves
both the constraint and the sign of $z(\eta^\star)$: the locality set is a cone.

\subsection{Separation oracle and acceptance}
\label{app:oracle}
By Assumption~1, $\X\setminus\R$ is a finite union of boxes. For a single box $\R$ in $n$
dimensions it is split into at most $2n$ boxes, one per face of $\R$ not on the boundary of $\X$,
so two for the Van der Pol corner region. For a neuron $(w,b)$ and one such box $Y$, the oracle
solves $\max_{y\in Y}w^\top h_L(y)+b$ with the encoding of \citet{tjeng2019evaluating}. Interval
propagation over $Y$ bounds each hidden pre-activation $\hat z\in[l,u]$. A ReLU with $u\le0$ is
fixed off, one with $l\ge0$ is fixed on, and an unstable one receives a binary $\delta$ with
$a\ge0$, $a\ge\hat z$, $a\le u\delta$ and $a\le\hat z-l(1-\delta)$. The objective is linear in
$h_L$, so the program is exact. One pass solves one program per neuron and per box, with
HiGHS \citep{huangfu2018parallelizing} at relative gap $0$, so each optimum is proved. On the two
boxes of the Van der Pol corner, the programs have $46$ and $34$ binaries, $144$ and $132$
variables and $187$ and $158$ constraints. Taking the closed boxes maximises over
$\cl(\X\setminus\R)$, which by continuity has the same supremum.

\begin{remark}[Acceptance, tolerance and failures]
\label{rem:accept}
A pass accepts the adapter when every program returns a proved optimum $\mu\le\delta$, with
$\delta=10^{-6}$. On $\X\setminus\R$ each $\mathrm{ReLU}(z_p)$ is then at most $\delta$, so
$\|\Phi\|_\infty\le\|M\|_\infty\delta$ there, with $\|M\|_\infty$ the largest absolute row sum. An
inherited bound holds for $\N'$ once this amount is added. Re-running the oracle on the delivered
networks gives violations of about $10^{-7}$ and a change below $5\times10^{-7}$ outside $\R$,
below the printed precision of every bound. For the Van der Pol correction of Section~6.1, the
output-side check returns exactly $0$: it adds the adapter's ReLUs to the program and maximises
$\pm\Phi_j$ over both boxes of $\X\setminus\R$ at gap $0$ ($8$ solves, $24$ seconds). A program
that reaches its time limit returns no proved bound and stops the construction. If every restart
reaches the round cap $K$ without an accepted pass, the code sets $W_{\mathrm{up}}=0$, so $\Phi=0$
and $\N'=\N$. No correction reported in the paper came from either case.
\end{remark}

\subsection{Correctability program}
\label{app:lp}
For $x\in\R$ and a nonempty $\Hoff$, the linear program
\[
  \max_{w,b}\ w^\top h_L(x)+b\quad\text{s.t.}\quad\|w\|_\infty\le1,\ (w,b)\in\Omega(\Hoff)
\]
has a positive optimum if and only if $h_L(x)\notin\conv(\Hoff)$, by the separating hyperplane
theorem \citep{boyd2004convex}. The norm bound only fixes the scale of the cone. A positive optimum
marks $x$ correctable and returns a separating neuron in $\Omega(\Hoff)$, and a nonpositive one
marks $x$ frozen. The code counts $x$ as correctable when the optimum exceeds $10^{-7}$.

\begin{remark}[Direction of the diagnostics]
\label{rem:onesided}
The working set satisfies $\conv(\Hoff)\subseteq\conv(h_L(\X\setminus\R))$, so by
Corollary~\ref{cor:mono} its correctable set contains the true one. A point found frozen is frozen
(Proposition~\ref{prop:frozen}), so the frozen-point floor is a lower estimate. A point found
correctable may be frozen against the true hull, so the measured correctable fraction is an upper
estimate. Adding off-region features can only lower it, which Table~\ref{tab:enrichment} measures.
\end{remark}

\subsection{The construction as an exchange method}
\label{app:exchange}
The construction is an exchange method for a constraint indexed by the infinite set
$\X\setminus\R$, with the mixed-integer program as its oracle
\citep{blankenship1976infinitely,mutapcic2009cutting}. For a convex inner problem, these methods
give feasible accumulation points and finite termination at a fixed tolerance. Training is not
convex, so neither result carries over, and no termination is claimed
\citep{boetius2023robust}. Soundness does not depend on termination: the working set is a
relaxation of the true constraint, and locality is proved at acceptance against the true off-region
set (Remark~\ref{rem:accept}). If no restart terminates within $K$ rounds, the construction
returns $\Phi=0$.

\subsection{Training and projection}
\label{app:training}
On $N$ points $x_i$ sampled from $\R$, with $e_i=\|f(x_i)-\N'(x_i)\|_\infty$, the adapter
minimises
\begin{gather*}
  \mathcal{L}=\tau\log\Big(\frac1N\sum_{i=1}^{N}\exp(e_i/\tau)\Big),\\
  \max_ie_i-\tau\log N\le\mathcal{L}\le\max_ie_i,
\end{gather*}
a smooth surrogate of the sampled maximum, whose own subgradient involves a single sample. The
temperature is $\tau=\max(10^{-4},0.05\,e_0)$, with $e_0$ the largest sampled error of $\N$ on
$\R$. Every $5$ epochs and at the end, each neuron is projected onto $\Omega(\Hoff)$,
\begin{align*}
  &\min_{w,b}\ \tfrac12\big(\|w-w_p\|_2^2+(b-b_p)^2\big)\\
  &\ \text{s.t.}\ \ w^\top\eta+b\le0,\ \forall\eta\in\Hoff,
\end{align*}
a quadratic program in $n_L+1=25$ variables with one constraint per feature of $\Hoff$, solved by
OSQP \citep{stellato2020osqp} at absolute and relative tolerance $10^{-9}$, without polishing and
within $20{,}000$ iterations. The $d$ neurons do not couple, so the projection splits into $d$
programs. It carries no guarantee: a neuron left slightly outside $\Omega(\Hoff)$ is caught by the
next pass of the oracle. $W_{\mathrm{up}}$ starts at $0$, so $\Phi=0$ at the start, and training
keeps the best state scored after projection, which is never worse than $\Phi=0$.

\subsection{Bound propagation}
\label{app:bp}
Section~6.3 compares the lazy construction with bound propagation. The complement
$\X\setminus\R$ is covered by at most $2n$ boxes, each split into $q$ pieces, and each piece is
propagated through the frozen layers to a box of features with centre $c^k$ and radius $r^k$, by
interval bound propagation \citep{gowal2019scalable} or CROWN \citep{zhang2018efficient}.
Requiring a neuron to be off on each feature box gives
\[
  w^\top c^k+|w|^\top r^k+b\le0,\qquad k=1,\dots,2nq.
\]
Each feature box contains the true features, so the resulting hull is larger than needed and, by
Corollary~\ref{cor:mono}, the correctable set smaller. A finer cover or CROWN tightens it.

\subsection{Evaluating the floors}
\label{app:floors-eval}
The frozen-point floor of a box $B$ is the largest base error over the points of $B$ found frozen.
For the Van der Pol floor map (Table~\ref{tab:floormap}), $H$ in Proposition~\ref{prop:frozen} is
the features of $1{,}000$ points sampled from $\X\setminus B$, and $200$ points of $B$ are tested.
Sampling can only miss frozen points, so this value is a lower estimate. The curvature floor uses
the segment through the centre of the box parallel to $x_1$, and $r$ is counted by a sweep of
$4{,}000$ points. A sweep can miss breakpoints, which raises the floor. The code estimates $\kappa$
by second differences at $400$ points. On Van der Pol this is exact, since along such a segment
$\frac{d^2}{dt^2}f_2=-2x_2$ is constant. On the flagship region, $\kappa=6$, $r=2$ and $T=1.05$
give $\varphi(\R)\approx1.6\times10^{-4}$. There the frozen-point floor uses $3{,}000$ samples
of $\R$, and the correctable fraction a regular $120\times120$ grid of $\R$. Over the $36$ boxes the largest curvature floor is
$1.2\times10^{-4}$, more than $1{,}000$ times below the smallest certified bound, $0.143$, so every
nonzero $\varphi(B)$ comes from the frozen-point floor.

\section{Experimental setup}
\label{app:setup}

\subsection{Hardware and software}
\label{app:hardware}
All runs use one laptop with an Intel Core Ultra~7 155H CPU ($22$ logical cores) under Linux,
without GPU. The software is Python~3.10.12, PyTorch~2.10.0 \citep{paszke2019pytorch},
NumPy~1.26.4, SciPy~1.15.3 \citep{virtanen2020scipy} with its HiGHS interface, OSQP~1.1.3, and
Marabou \citep{katz2019marabou,wu2024marabou} through maraboupy~2.0.0, called by the certifier of
\citet{mathiesen2025certified} at version 0.1.0, used without modification. Certification runs
on one core unless stated otherwise.

\subsection{Systems}
\label{app:systems}
All systems are benchmarks of \citet{mathiesen2025certified}. Table~\ref{tab:systems} lists the
domains, grids and uses. The fields are, with $\omega=0.4$, $\beta=5\times10^{-3}$ and
$\gamma=0.3$:
\begin{itemize}
\item Van der Pol: $f(x)=(x_2,\ (1-x_1^2)x_2-x_1)^\top$.
\item JetEngine: $f(x)=(-x_2-\frac32x_1^2-\frac12x_1^3-\frac1{10},\ 3x_1-x_2)^\top$.
\item Exponential: $f(x)=(-\sin(e^{x_2^3+1})-x_2^2,\ -x_1)^\top$.
\item Sine2D: $f(x)=(\sin(\frac12x_2),\ -\sin x_1)^\top$.
\item SteamGovernor: $f(x)=(x_2,\ \frac12x_3^2\sin(2x_1)-\sin x_1-3x_2,\ 1-\cos x_1)^\top$.
\item VortexShedding3D: $f(x)=(x_2,\ -\omega^2x_1-\beta x_2(x_1^2+x_3^2),\
  -\beta x_3+\sin(\omega x_1))^\top$.
\item VortexShedding4D: the first two components as in 3D, then
  $-\beta x_3+\sin(\omega x_1)+\gamma x_4$ and
  $-\beta x_4+\gamma\big(\sin(x_1x_3)-\frac12x_2x_3^2+\frac15\cos(\omega x_2)\big)$.
\item Quadcopter, angular velocities $(x_1,x_2,x_3)^\top$ and squared rotor speeds
  $(x_4,\dots,x_7)^\top$: $f(x)=\big(0.2(x_4-x_6)+x_2x_3,\ 0.2(x_5-x_7)-x_1x_3,\
  0.5(x_4-x_5+x_6-x_7)\big)^\top$.
\end{itemize}

\begin{table}[t]
\centering
\small
\setlength{\tabcolsep}{3pt}
\begin{tabular}{@{}lccl@{}}
\toprule
system & $n$ & $\X$ & used in \\
\midrule
Van der Pol & $2$ & $[-3,3]^2$ & 6.1 to 6.3 \\
JetEngine & $2$ & $[-1,1]^2$ & 6.4 \\
Exponential & $2$ & $[-1,1]^2$ & 6.4 \\
Sine2D & $2$ & $[-\pi,\pi]^2$ & 6.4 \\
SteamGovernor & $3$ & $[-1,1]^3$ & 6.4 \\
VortexShedding3D & $3$ & $[-2,2]^3$ & 6.3, 6.4 \\
VortexShedding4D & $4$ & $[-2,2]^3\times[-1,1]$ & 6.3 \\
Quadcopter & $7$ & $[-1,1]^3\times[0,10]^4$ & 6.3 \\
\bottomrule
\end{tabular}
\caption{Benchmark systems. Van der Pol is certified on a $6\times6$ grid (and the finer grids of
Table~2), the two-dimensional systems of Section~6.4 on a $5\times5$ grid and the
three-dimensional ones on a $3\times3\times3$ grid. The dimension study of Section~6.3 builds
the locality constraint only, so VortexShedding4D and Quadcopter are never certified.}
\label{tab:systems}
\end{table}

\paragraph{Selected regions.}
In Sections~6.1, 6.2 and~6.4, $\R$ is centred on the largest sampled error of $\N$, over a
$200\times200$ grid on Van der Pol and $40{,}000$ uniform samples elsewhere. Its half-width is
$0.35$ times that of $\X$ on each axis, and it is clipped to $\X$. On Van der Pol the peak is the
corner $(-3,-3)$, which gives $\R=[-3,-1.95]^2$, and on Exponential it gives
$\R=[-0.205,0.495]\times[-0.639,0.061]$. In the worst-first loops, $\R$ is the worst box itself.
In the dimension study, $\R$ is the box of side $1$ at the lower corner of $\X$.

\paragraph{Base networks.}
Every base network is a $[24,24]$ ReLU network, except the two other sizes of
Table~\ref{tab:netsize}, trained by the routine of
\citet{mathiesen2025certified}: AdamW at learning rate $10^{-3}$ with weight decay $10^{-4}$, a
cosine schedule down to $10^{-6}$, batch size $4{,}096$, fresh uniform samples every $50$ epochs,
loss $\mathrm{MSE}+10^{-3}\max_i\|\N(x_i)-f(x_i)\|_\infty$, seed $0$. Training runs $4{,}000$ epochs,
and $5{,}000$ for the three higher-dimensional systems of the dimension study.

\subsection{Certification}
\label{app:cert}
The certifier bounds the error on a box with a first-order Taylor model and discharges each query
with Marabou, splitting a box adaptively up to $300$ times. A query is one call on one box at one
target, as in Section~6. The bound $\varepsilon_B$ is the smallest target certified by $7$
bisection steps on $[0,u]$, with $u=\max(0.03,\,1.6\,s_B)$ and $s_B$ the largest error of the
network on a regular grid of $9$ points per axis in $B$. Its resolution is $u/2^7$, which is $0.010$
on the worst Van der Pol box. A box that fails at $u$ would carry no certificate. None did on the
Van der Pol networks of Table~1, where $\varepsilon_B\le0.85\,u$ on every box. Certification of a
fixed network returns identical bounds on every run, while the number of queries varies by a few
tenths of a percent ($15{,}711$ against $15{,}767$ for the base network).

\subsection{Correction settings}
\label{app:settings}
Every correction uses $d=16$, the Adam optimiser \citep{kingma2015adam} at learning rate
$10^{-2}$ with a cosine schedule down to $10^{-4}$, projection every $5$ epochs, and best-of-restarts
selection by sampled error on $4{,}000$ points of $\R$, a converged restart always preferred.
Table~\ref{tab:settings} lists what differs between experiments. These values were fixed during
development and not tuned per system. The quantities varied on purpose are those a table reports:
$d$ (Table~\ref{tab:curvature}), the penalty weight (Table~\ref{tab:penalised}), the seed
(Table~\ref{tab:seeds}) and the split cap (Table~\ref{tab:slack}).

\begin{table}[t]
\centering
\small
\setlength{\tabcolsep}{3pt}
\begin{tabular}{@{}lccccc@{}}
\toprule
experiment & restarts & samples & epochs & $K$ & limit \\
\midrule
Van der Pol, one region & $4$ & $4{,}000$ & $1{,}500$ & $20$ & $8$\,s \\
Van der Pol, loop & $4$ & $5{,}000$ & $1{,}500$ & $30$ & $8$\,s \\
seeds, price, 3D loop & $4$ & $4{,}000$ & $1{,}500$ & $20$ & $60$\,s \\
other systems & $3$ & $4{,}000$ & $1{,}500$ & $20$ & $60$\,s \\
dimension study & $1$ & $4{,}000$ & $1{,}000$ & $20$ & $60$\,s \\
\bottomrule
\end{tabular}
\caption{Settings per experiment. Samples are training points in $\R$, epochs the maximum, with
patience $300$ ($200$ for the dimension study), $K$ the round cap and the limit the time limit of
one separation program. The Van der Pol loop used at most $16$ rounds per step, so its cap of
$30$ was never reached and a cap of $20$ gives the same run.}
\label{tab:settings}
\end{table}

\subsection{Baselines}
\label{app:baselines}
The fine-tunings of Table~1 continue training $\N$ for $1{,}000$ steps of Adam at learning rate
$10^{-3}$ from a fixed seed. Each step draws $2{,}000$ uniform points from $\X$ and $2{,}000$ from
$\R$ and minimises the sum of the mean $\ell_\infty$ errors over the two sets, so $\R$ weighs as
much as the whole domain. Global fine-tuning trains all weights, and last-layer fine-tuning only the
output layer. The penalised variant adds $\lambda$ times the mean of
$\|\N'(x)-\N(x)\|_\infty$ over points of $\X\setminus\R$, for $\lambda\in\{0.1,1,10,100\}$.
Each fine-tuned network is re-certified on all $36$ boxes with the settings of
Appendix~\ref{app:cert}. A box counts as looser when its bound rises by more than $10^{-3}$. The
residual outside $\R$ is the largest $\|\N'-\N\|_\infty$ over $8{,}000$ uniform points of $\X$
outside $\R$.

\subsection{Code and compute}
\label{app:code}
The code (\codefootnote) contains the frozen network and adapter, the locality set,
oracle, projected trainer and floors, the box certificate and footprint re-certification, the
benchmark fields, one script per experiment and figure, the trained networks in ONNX format and the
result files. Figures and tables regenerate from the stored results with NumPy, SciPy, PyTorch and
matplotlib. Certified bounds additionally need the certifier of \citet{mathiesen2025certified} and
Marabou, which are not redistributed. The runs that recorded their duration total $10.4$ hours of
wall-clock time.

\onecolumn
\section{Measurements behind the paper's numbers}
\label{app:results}
Certified bounds come from the certifier. Values marked as sampled are maxima of the error over a
finite sample and are diagnostics only. Tables~\ref{tab:loop} to~\ref{tab:netsize} concern Van der Pol (Sections~6.1 to~6.3),
Tables~\ref{tab:dimension} and~\ref{tab:enrichment} the dimension study (Section~6.3), and
Table~\ref{tab:loop3d} the loop on SteamGovernor (Section~6.4).

\noindent
\begin{flowtable}
\setlength{\tabcolsep}{3pt}
\begin{tabular}{@{}clcccrr@{}}
\toprule
 & & \multicolumn{2}{c}{$\varepsilon_{B^\star}$} & & & \\
\cmidrule(lr){3-4}
$k$ & box $B^\star$ & before & after & $\varepsilon_{\mathcal{C}}$ & queries & rounds \\
\midrule
0 & & & & $0.822$ & & \\
1 & $(-2.5,-2.5)$ & $0.822$ & $0.288$ & $0.774$ & $2{,}120$ & $15$ \\
2 & $(-2.5,+2.5)$ & $0.774$ & $0.245$ & $0.664$ & $2{,}719$ & $10$ \\
3 & $(+2.5,-2.5)$ & $0.664$ & $0.324$ & $0.455$ & $1{,}517$ & $16$ \\
4 & $(+2.5,+2.5)$ & $0.455$ & $0.173$ & $0.416$ & $2{,}910$ & $13$ \\
5 & $(-2.5,-0.5)$ & $0.416$ & $0.416$ & $0.416$ & & \\
\bottomrule
\end{tabular}
\captionof{table}{The worst-first loop on Van der Pol (Section~6.1). Each step re-certifies a footprint of
$4$ boxes. The queries sum to $9{,}266$. The corrected boxes fall by $65$, $68$, $51$ and
$62\%$. Here $\R$ is the box itself, so step $1$ ends at $0.288$ rather than the $0.316$ of the
region $[-3,-1.95]^2$. At step $5$ no admissible adapter lowers the bound of the edge box, and the
loop stops.}
\label{tab:loop}
\end{flowtable}\hfill
\begin{flowtable}
\begin{tabular}{@{}lcccc@{}}
\toprule
seed & sampled & $\varepsilon_B$ & queries & rounds \\
\midrule
$0$ & $0.285$ & $0.316$ & $1{,}889$ & $13$ \\
$10$ & $0.283$ & $0.286$ & $2{,}310$ & $14$ \\
$20$ & $0.283$ & $0.286$ & $2{,}326$ & $13$ \\
\bottomrule
\end{tabular}
\captionof{table}{The Van der Pol correction of Section~6.1 at three seeds, on the box $(-2.5,-2.5)$ of base
bound $0.822$. Restart $k$ of seed $s$ uses initialisation $s+k$, so seeds $0$, $10$ and $20$ share
no initialisation. Seed $0$ reproduces the bound of Section~6.1, whose run took $1{,}893$ queries
for the same footprint (Appendix~\ref{app:cert}). After the correction,
$\varepsilon_{\mathcal{C}}=0.774$ at every seed, held by the box $(-2.5,2.5)$, which $\R$ does
not intersect.}
\label{tab:seeds}
\end{flowtable}\par\bigskip

\noindent
\begin{flowtable}
\begin{tabular}{@{}lccc@{}}
\toprule
box & sampled & $\varepsilon_B$ & difference \\
\midrule
$(-2.5,-2.5)$ & $0.8026$ & $0.8216$ & $0.0190$ \\
$(-2.5,+2.5)$ & $0.7521$ & $0.7741$ & $0.0220$ \\
$(+2.5,-2.5)$ & $0.6415$ & $0.6637$ & $0.0221$ \\
$(+2.5,+2.5)$ & $0.4403$ & $0.4551$ & $0.0147$ \\
$(-2.5,-0.5)$ & $0.4102$ & $0.4159$ & $0.0058$ \\
$(-2.5,-1.5)$ & $0.3899$ & $0.3931$ & $0.0031$ \\
\bottomrule
\end{tabular}
\captionof{table}{Certifier slack on the six worst boxes of $\N$, the sampled maximum taken on the $9\times9$
grid of Appendix~\ref{app:cert}. The difference bounds what more certification can remove. Over
the $36$ boxes it averages $0.0044$ and is at most $0.0221$. Raising the split cap from $300$ to
$3{,}000$ and the bisection to $12$ steps lowers the worst box to $0.8118$ in $166$ queries
($2$ seconds).}
\label{tab:slack}
\end{flowtable}\hfill
\begin{flowtable}
\setlength{\tabcolsep}{3.5pt}
\begin{tabular}{@{}llcccc@{}}
\toprule
box & position & base & constrained & free & price \\
\midrule
$(-2.5,-2.5)$ & corner & $0.766$ & $0.291$ & $0.175$ & $0.116$ \\
$(-2.5,+2.5)$ & corner & $0.714$ & $0.279$ & $0.242$ & $0.037$ \\
$(+2.5,-2.5)$ & corner & $0.652$ & $0.320$ & $0.320$ & $0.000$ \\
$(+2.5,+2.5)$ & corner & $0.406$ & $0.167$ & $0.172$ & $0.000$ \\
$(-2.5,-0.5)$ & edge & $0.412$ & $0.412$ & $0.299$ & $0.113$ \\
$(-0.5,-1.5)$ & interior & $0.313$ & $0.313$ & $0.191$ & $0.122$ \\
\bottomrule
\end{tabular}
\captionof{table}{Price of neuron-wise locality, as sampled errors on $4{,}000$ uniform points of each box.
The free adapter is the same adapter trained without projection, the better of a cold start and a
start from the constrained solution, and the price is constrained minus free, set to $0$ when
negative ($-0.005$ on one box). A trained value is not an optimum, so the price is measured and
bounds nothing. On the edge and interior boxes the constrained adapter leaves the error unchanged.}
\label{tab:price}
\end{flowtable}\par\bigskip

\noindent
\begin{flowtable}
\begin{tabular}{@{}llccc@{}}
\toprule
box & position & $\varepsilon_B$ & frozen & curvature \\
\midrule
$(-2.5,-2.5)$ & corner & $0.8216$ & $0$ & $4.3\times10^{-5}$ \\
$(-2.5,+2.5)$ & corner & $0.7741$ & $0$ & $3.0\times10^{-5}$ \\
$(+2.5,-2.5)$ & corner & $0.6637$ & $0$ & $2.2\times10^{-5}$ \\
$(+2.5,+2.5)$ & corner & $0.4551$ & $0$ & $8.9\times10^{-6}$ \\
$(-2.5,-0.5)$ & edge & $0.4159$ & $0$ & $8.7\times10^{-6}$ \\
$(-0.5,-1.5)$ & interior & $0.3151$ & $0$ & $7.2\times10^{-5}$ \\
$(-0.5,-2.5)$ & edge & $0.2972$ & $0.1968$ & $4.3\times10^{-5}$ \\
\bottomrule
\end{tabular}
\captionof{table}{The two floors of Section~5.5 on the boxes of Tables~\ref{tab:loop} and~\ref{tab:price},
and on the box $(-0.5,-2.5)$ that attains $\max_B\varphi(B)=0.197$. Seven of the $36$ boxes have a
nonzero frozen-point floor, four interior and three edge boxes. A zero floor does not promise a
reduction: the edge and interior boxes above have zero floors and do not improve.}
\label{tab:floormap}
\end{flowtable}\hfill
\begin{flowtable}
\begin{tabular}{@{}lcccr@{}}
\toprule
$d$ & floor & constrained & free & ratio \\
\midrule
$1$ & $0.0078$ & $0.470$ & $0.250$ & $60$ \\
$2$ & $0.0035$ & $0.470$ & $0.094$ & $135$ \\
$4$ & $0.0013$ & $0.470$ & $0.088$ & $376$ \\
$8$ & $0.0004$ & $0.282$ & $0.078$ & $730$ \\
$16$ & $0.0001$ & $0.282$ & $0.043$ & $2{,}608$ \\
\bottomrule
\end{tabular}
\captionof{table}{Curvature floor against sampled errors on a target built so that curvature would bind,
$f(x)=(4x_1^2,0)^\top$ on $\X=[0,2]^2$ with $\R=[0,1]^2$, where $\kappa=8$ exactly and $r=3$. The ratio
is constrained error over floor, and the base error on $\R$ is $0.470$. Scaling the curvature
scales floor and error together: the ratio at $d=1$ is $60$ and $69$ for the coefficients $4$ and
$40$.}
\label{tab:curvature}
\end{flowtable}\par\bigskip

\noindent
\begin{flowtable}
\setlength{\tabcolsep}{3pt}
\begin{tabular}{@{}lcccccr@{}}
\toprule
$\lambda$ & $\varepsilon_{\mathcal{C}}$ & on $\R$ & residual & changed & looser & queries \\
\midrule
$0.1$ & $0.909$ & $0.585$ & $0.551$ & $32$ & $18$ & $16{,}467$ \\
$1$ & $0.821$ & $0.671$ & $0.388$ & $32$ & $15$ & $16{,}416$ \\
$10$ & $0.784$ & $0.732$ & $0.148$ & $32$ & $19$ & $15{,}676$ \\
$100$ & $0.865$ & $0.865$ & $0.059$ & $32$ & $14$ & $14{,}993$ \\
ours & $0.774$ & $0.393$ & $0$ & $0$ & $0$ & $1{,}893$ \\
\bottomrule
\end{tabular}
\captionof{table}{Global fine-tuning with a locality penalty of weight $\lambda$ (Appendix~\ref{app:baselines}).
``Changed'' and ``looser'' count the $32$ boxes outside $\R$ whose bound moves or rises. The
residual falls tenfold over the sweep but never reaches $0$, so every run needs a full
re-certification. Table~1 reports $\lambda=10$, the lowest $\varepsilon_{\mathcal{C}}$.}
\label{tab:penalised}
\end{flowtable}\hfill
\begin{flowtable}
\setlength{\tabcolsep}{4pt}
\begin{tabular}{@{}lrr@{}}
\toprule
stage & queries & seconds \\
\midrule
certification of $\N$, $36$ boxes & $15{,}767$ & $281$ \\
construction of the correction & & $1{,}569$ \\
re-certification of the footprint & $1{,}893$ & $62$ \\
full re-certification of $\N'$ & $16{,}109$ & $530$ \\
\bottomrule
\end{tabular}
\captionof{table}{Cost of the Van der Pol correction on $36$ boxes. The construction (oracle and training,
$4$ restarts, $13$ rounds) is timed on one thread and reproduces the stored $\N'$ to within
$6\times10^{-8}$. Its cost is paid once per region.}
\label{tab:timing}
\end{flowtable}\par\bigskip

\noindent
\begin{flowtable}
\setlength{\tabcolsep}{4pt}
\begin{tabular}{@{}rrrrr@{}}
\toprule
 & & \multicolumn{2}{c}{queries} & \\
\cmidrule(lr){3-4}
boxes & footprint & ours & full & ratio \\
\midrule
$36$ & $4$ & $1{,}893$ & $16{,}109$ & $8.5$ \\
$144$ & $9$ & $2{,}178$ & $33{,}078$ & $15.2$ \\
$576$ & $25$ & $3{,}723$ & $61{,}121$ & $16.4$ \\
$2{,}304$ & $81$ & $6{,}497$ & $125{,}702$ & $19.3$ \\
\bottomrule
\end{tabular}
\captionof{table}{The correction of Section~6.1 certified on four grids, extending Table~2. On every grid
$\varepsilon_{\mathcal{C}}$ falls from $0.822$ to $0.774$ and no box outside $\R$ gets looser.
The $144$-box row comes from a run on $6$ cores, the others from single-core runs.}
\label{tab:app-grid}
\end{flowtable}\hfill
\begin{flowtable}
\setlength{\tabcolsep}{3pt}
\begin{tabular}{@{}lccccc@{}}
\toprule
 & & \multicolumn{2}{c}{certifier} & \multicolumn{2}{c}{construction} \\
\cmidrule(lr){3-4}\cmidrule(lr){5-6}
network & binaries & queries & seconds & rounds & s/round \\
\midrule
$[16,16]$ & $24$ & $7{,}975$ & $93$ & $15$ & $10.2$ \\
$[24,24]$ & $40$ & $15{,}718$ & $282$ & $13$ & $31.1$ \\
$[48,48]$ & $80$ & $22{,}788$ & $1{,}276$ & \multicolumn{2}{c}{aborted} \\
\bottomrule
\end{tabular}
\captionof{table}{Cost against the size of the Van der Pol network, on the $6\times6$ grid and the corner
region of side $1$. Binaries is the mean number of unstable ReLUs over the boxes of
$\X\setminus\R$. A round runs $32$ programs, one per neuron and box. At $[48,48]$ a program is not
proved optimal within $60$ seconds, and a run at $600$ seconds was stopped after $65$ minutes. The
networks are retrained at each size, with $\varepsilon_{\mathcal{C}}$ of $1.657$, $0.822$ and
$0.395$.}
\label{tab:netsize}
\end{flowtable}\par\bigskip

\noindent\hfil
\begin{widetable}
\begin{tabular}{@{}clcccccrr@{}}
\toprule
 & & \multicolumn{3}{c}{correctable fraction} & \multicolumn{4}{c}{lazy construction} \\
\cmidrule(lr){3-5}\cmidrule(lr){6-9}
$n$ & system & lazy & interval & CROWN & $|\Hoff|$ & rounds & seconds & s/round \\
\midrule
2 & Van der Pol & $1.00$ & $0.24$ & $0.75$ & $12$ & $13$ & $420$ & $32.3$ \\
3 & VortexShedding3D & $1.00$ & $0.00$ & $0.01$ & $18$ & $19$ & $1{,}138$ & $59.9$ \\
4 & VortexShedding4D & $1.00$ & $0.00$ & $0.02$ & $14$ & $15$ & $1{,}432$ & $95.5$ \\
7 & Quadcopter & $1.00$ & $0.00$ & $0.00$ & $19$ & $20$ & $3{,}734$ & $186.7$ \\
\bottomrule
\end{tabular}
\captionof{table}{The locality constraint across input dimension (Section~6.3), with $\R$ the corner box of
side $1$. Correctable fractions are measured on $2{,}000$ points of $\R$, against the working hull
for the lazy construction (an upper estimate, Remark~\ref{rem:onesided}) and at the finest cover,
$64$ to $224$ feature boxes, for bound propagation. A round trains the adapter and runs one oracle
pass. The times come from a second run, one system at a time. The run quoted in Section~6.3 took
$412$ and $3{,}718$ seconds at the two ends. The fractions, working sets and round counts are
deterministic given the seed.}
\label{tab:dimension}
\end{widetable}\hfil\par\bigskip

\noindent\hfil
\begin{flowtable}
\setlength{\tabcolsep}{3pt}
\begin{tabular}{@{}lccccc@{}}
\toprule
 & \multicolumn{4}{c}{correctable fraction after adding} \\
\cmidrule(lr){2-5}
system & $0$ & $500$ & $5{,}000$ & $50{,}000$ \\
\midrule
Van der Pol & $1.0000$ & $1.0000$ & $1.0000$ & $1.0000$ \\
VortexShedding3D & $1.0000$ & $1.0000$ & $1.0000$ & $0.9875$ \\
VortexShedding4D & $1.0000$ & $1.0000$ & $1.0000$ & $0.9590$ \\
Quadcopter & $1.0000$ & $1.0000$ & $1.0000$ & $1.0000$ \\
\bottomrule
\end{tabular}
\captionof{table}{Correctable fraction after adding random off-region features to the working sets of
Table~\ref{tab:dimension}, on $2{,}000$ points of $\R$. Each entry is still an upper estimate.
Locality is proved against the true off-region set, so no guarantee depends on these values.}
\label{tab:enrichment}
\end{flowtable}\hfil\par\bigskip

\noindent\hfil
\begin{widetable}
\begin{tabular}{@{}clcccccr@{}}
\toprule
 & & \multicolumn{2}{c}{$\varepsilon_{B^\star}$} & & & & \\
\cmidrule(lr){3-4}
$k$ & centre of $B^\star$ & before & after & $\varepsilon_{\mathcal{C}}$ & footprint & queries & rounds \\
\midrule
1 & $(-0.67,0.67,0.67)$ & $0.1201$ & $0.0866$ & $0.1123$ & $8$ & $1{,}847$ & $11$ \\
2 & $(-0.67,0.67,0)$ & $0.1123$ & $0.0865$ & $0.0943$ & $12$ & $2{,}860$ & $11$ \\
3 & $(-0.67,0.67,-0.67)$ & $0.0943$ & $0.0943$ & $0.0943$ & $8$ & $1{,}656$ & $12$ \\
\bottomrule
\end{tabular}
\captionof{table}{The worst-first loop on SteamGovernor, $27$ boxes (Section~6.4). The footprint
re-certified at each step is $8$ or $12$ boxes, while Corollary~\ref{cor:strict} needs only the
corrected box. The residual outside $\R$ is $0$ on $4{,}000$ samples at every step, and one of the
$16$ adapter neurons is active in $\R$.}
\label{tab:loop3d}
\end{widetable}\hfil\par\bigskip

\end{document}